\documentclass[fleqn,usenatbib]{rasti}

\usepackage{newtxtext,newtxmath}

\usepackage[T1]{fontenc}

\DeclareRobustCommand{\VAN}[3]{#2}
\let\VANthebibliography\thebibliography
\def\thebibliography{\DeclareRobustCommand{\VAN}[3]{##3}\VANthebibliography}

\usepackage{graphicx}	
\usepackage{amsmath}	
\usepackage{rotating}   
\usepackage{rotfloat}   
\usepackage{pdflscape}  
\usepackage{gensymb}    
\usepackage{caption}    
\usepackage{graphicx,subcaption}  
\usepackage{multirow}

\title[Training CNNs on morphological annotations]{Training Convolutional Neural Networks on morphological annotations to automate the classification of double-lobed radio galaxies}

\author[A. Alam et al.]{
A. Alam,$^{1}$\thanks{E-mail: a.alam-2019@hull.ac.uk}
K.~A. Pimbblet,$^{1,2}$
Y.~A. Gordon$^{3}$
\\
$^{1}$E.A. Milne Centre for Astrophysics, University of Hull, Cottingham Road, Kingston-upon-Hull, HU6 7RX, UK\\
$^{2}$Centre of Excellence for Data Science, AI, and Modelling (DAIM), University of Hull, Cottingham Road, Kingston-upon-Hull, HU6 7RX, UK\\
$^{3}$Department of Physics, University of Wisconsin-Madison, 1150 University Ave, Madison, WI 53706, USA
}

\date{Accepted XXX. Received YYY; in original form ZZZ}

\pubyear{\the\year{}}

\begin{document}
\label{firstpage}
\pagerange{\pageref{firstpage}--\pageref{lastpage}}
\maketitle

\begingroup
\renewcommand{\thefootnote}{}
\footnotetext{This is a pre-copyedited, author-produced PDF of an article accepted for publication in RAS Techniques and Instruments (RASTI) following peer review.}
\endgroup

\begin{abstract}
We explore a combination of morphological annotations and deep learning to automate the identification of double-lobed radio sources from the Rapid ASKAP Continuum Survey (RACS). We create multiple morphological tags defined by specific criteria, including the presence or absence of features such as cores, jets, tails or plumes, and double lobes. We annotate 3,252 complex multi-Gaussian sources from RACS using these tags. We focus on `double-lobed' sources for deep learning while excluding sources also tagged as `uncertain'. The dataset is split into a training sample of 1,655 sources, a validation sample of 710 sources, and a test sample of 592 sources. There is moderate class imbalance across all three samples with double-lobed sources being more common than non double-lobed sources. We introduce rotational and flipping invariance to the training sample to increase variability and this yields 14,895 sources. We optimise the hyperparameters of a convolutional neural network (CNN) using Bayesian search via Optuna. The training and validation samples are recombined for five-fold stratified cross-validation. In each fold, augmentation is applied only to the training data and the CNN is trained using the optimised hyperparameters. Following cross-validation, a final CNN is trained on all available sources before being evaluated on the unseen test sample. Despite class imbalance and subjective manual tagging, the test sample achieves an accuracy of 86$\%$ and AUC of 0.92 showing strong class discrimination and identification of double-lobed sources. This work presents a scalable and efficient method for classifying complex radio morphologies in large-scale radio surveys.
\end{abstract}




\section{Introduction}

\begin{figure}
    \centering
    \includegraphics[width=1.0\columnwidth]{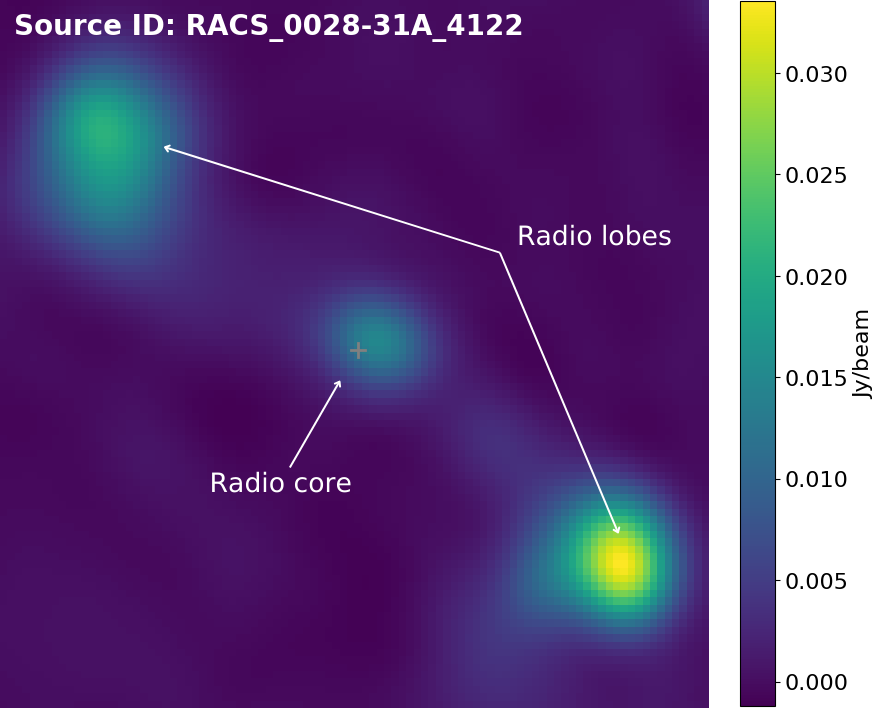}
    \caption[Example of a double-lobed radio galaxy from RACS-Low]{An example of a double-lobed radio galaxy from RACS-Low, which displays a typical structure with a visible radio core and two lobes aligned linearly with respect to the core. The source positions (RA, Dec) from the catalogue is centred in the image cutout, and as such we generally expect the source or the central component for extended sources to be as seen here (in this case we see that the the radio core neatly aligns with the cross-hair at the centre).} 
    \label{fig:double_lobe}
\end{figure}

Active Galactic Nuclei (AGN) emit emission throughout the electromagnetic spectrum (\citealp{Padovani2017}), however for a fraction of AGN, around 10-20$\%$ (\citealp{Kellermann1989}, \citealp{Best2004}), the synchrotron emission from its relativistic jets produces powerful radio emission and this yields the dominant emission mechanism for radio-loud AGN (RLAGN; \citealp{Sadler1989}, \citealp{Kellermann1989}, \citealp{Urry1995}, \citealp{Urry2003}). RLAGN can be classified into different morphological classes based on visual inspections of their structures. Such inspections can identify the presence or absence of certain structural features or characteristics and are used to categorise them into different morphological classifications. Some of the common features of RLAGN include: the radio core or central engine, jets, hot spots, lobes, and plumes (\citealp{Miley1980}, \citealp{Leahy1993}, \citealp{Leahy1995}). Jets are collimated, relativistic radio emitting structures that start from the radio core and can extend to vast distances into the intergalactic medium. The relativistic jets interact with the surrounding medium and can inject energy from the AGN and as a result influence the star-formation rate by heating the gas (\citealp{Croton2005}). In addition, AGN can also influence galaxy evolution via feedback by regulating the growth of galaxies and clusters (\citealp{HardcastleCroston}). Hotspots are high-brightness regions where the jets terminate or bend, and they are created as a result of shock acceleration when the fast-moving jets hit the surrounding matter. Lobes are larger regions of emission that are powered by the relativistic jets emitted from the supermassive black hole (SMBH) and can occur between the core and the hot spots or often beyond the hot spots. A well-known example of RLAGN morphology classification is the Fanaroff-Riley classification, where radio galaxies are classified as FR I (or edge-darkened) galaxies where the radio emission peaks nearer to the core, or FR II (or edge-brightened) galaxies which have double radio lobes with hot spots (\citealp{Fanaroff&Riley}). The difference between these two classes is believed to be closely related to jet dynamics and its interactions with the surrounding medium (\citealp{Saripalli}, \citealp{MiraghaeiBest2017}, \citealp{Mingo2019}, \citealp{Croston2019}). For example, FR I radio galaxies are thought to have jets which are initially relativistic but then decelerate as they interact with its environment, whereas FR II radio galaxies have jets which remain relativistic for longer and cease in a hotspot (\citealp{Bicknell1995}, \citealp{LaingBridle2002}, \citealp{KaiserBest2007}).

Asymmetries in shape, length, and brightness have been observed and could be the result of factors such as Doppler boosting, orientation effects, environmental density, among others (\citealp{GopalKrishna2004}). For example, one radio lobe might appear larger or brighter than its counterpart on the opposite side of the central host, and this can be attributed to relativistic beaming or orientation effects, where one of the jets is pointed towards our line of sight such that the lobe it feeds into appears brighter than the other. In addition, asymmetry can be caused by environmental factors, such as differences in local density or pressure, which might cause one jet to decelerate or terminate sooner, and this would arise in the lobes having different sizes or being at different distances from the central host (\citealp{JonesOwen1979}, \citealp{Morris2022}, \citealp{Rickel2025}). As such, they can be used as tracers of large-scale cosmic structures such as galaxy clusters (\citealp{Taylor2016}, \citealp{Rodman2019}, \citealp{Osinga2020}). Bending has been observed between the lobes where as the host galaxy interacts with its surrounding medium the ram pressure can bend the jets and give rise to morphological classes with a bent or warped appearance, for example wide-angle tail galaxies or WAT and narrow-angle tail galaxies or NAT (\citealp{OwenRudnick1976}, \citealp{RudnickOwen1976}). The angle of jet opening in the lobes of bent sources can provide crucial information on their interactions with the surrounding environment (\citealp{Blanton2000}, \citealp{Garon2019}, \citealp{Morris2022}). 

Current and next-generation radio continuum surveys are expected to explore the radio sky with significantly better resolution, coverage, and sensitivity, enabling them to detect tens of millions of new objects in the process. Recently, \citet{Gordon2023} catalogued 17,000 double-lobed radio galaxies from the Karl G. Jansky Very Large Array (VLA) Sky Survey (VLASS, \citealp{VLASS}), and \citet{Norris2025} catalogued 3500 sources from the Evolutionary Map of the Universe pilot survey (EMU, \citealp{EMU2}, \citealp{Norris2021}, \citealp{Hopkins2025}), suggesting approximately $\sim300,000$ sources from the full survey. The sheer volume of new sources will make cataloguing and classifying their morphology a challenging task, and traditional methods such as visual inspections become impractical due to the data volume. This is especially true for complex or extended radio sources with multiple components, where the term component refers to a multi-Gaussian output from a source-finding algorithm (\citealp{Norris2017}). The Radio Galaxy Zoo project (RGZ; \citealp{Banfield}, \citealp{RGZDR1}) aimed to demonstrate the power of citizen science by crowdsourcing the classifications to 12,000 citizen scientists. Although citizen science projects such as this are viable solutions for how large data volumes can potentially be handled, they still require considerable time and resources. As a result, the increasing scale of data creates the need for automated methods for identifying and classifying radio sources that are reliable, efficient, and scalable to large-scale radio surveys. 

Machine learning algorithms can be used to address this problem by automating the identification and classification of complex sources. These methods are usually divided into two approaches: supervised and unsupervised machine learning algorithms. Supervised machine learning requires a labelled dataset, whereas unsupervised machine learning does not need prior knowledge of the input data and instead focuses on identifying existing structures or patterns within the data. In \cite{Alam2025}, we used a self-organising map (SOM; \citealp{Kohonen1990}, \citealp{Kohonen2001}), a type of unsupervised machine learning, to efficiently identify and classify the morphologies of complex radio sources in the catalogue provided by the Rapid ASKAP Continuum Survey (RACS; \citealp{McConnell2020}). This work builds on \citet{Alam2025}, as we select the 3252 most unique sources within our SOM-derived catalogue (based on increasing Euclidean distance from the best-matching neurons), and conduct further morphological analysis by visually inspecting these sources and manually annotating the presence of specific morphological features or components such as cores, jets, tails or plumes, and double lobes. While traditional radio source classification is generally focused on broad morphology classes, for example FR I, FR II, compact, etc. (\citealp{Fanaroff&Riley}, \citealp{MiraghaeiBest2017}, \citealp{Mingo2019}), we adopt a feature or tag-centric approach to morphological analysis as proposed by \citet{Rudnick2021}. A tag-based approach such as this is an alternative to traditional classification methods due to its flexibility, as sources can have multiple tags simultaneously. As such, it can enable a more comprehensive and robust classification, especially for complex radio sources which may not always cleanly align with rigid classifications.

We train a convolutional neural network (CNN), a type of supervised machine learning used primarily for image classification (\citealp{CNN}, \citealp{CNN2}), on the subset tagged as `double-lobed' to explore how this method can be used for automatic tag-based classification. Double-lobed radio galaxies are an important class of RLAGNs, and they are characterised by two extended regions of radio emission (lobes) that are typically found on opposite sides of the central radio core host, although the latter is not always visible (see Figure \ref{fig:double_lobe} for an example of a double-lobed radio galaxy). In radio images, the lobes may appear disconnected or separated from each other and from the central core, but they tend to exhibit mirror-like symmetry with respect to the host and be roughly linearly aligned with each other (\citealp{Leahy1984}). In some cases, the radio emission from the lobes dominates the overall source such that the core appears faint or even absent. These double-lobed sources are scientifically important in astrophysics as they can provide insights into jet formation mechanism, feedback processes, among others. We select the `double-lobed' tag for the initial focus as it is a suitable test case for evaluating how well CNNs can learn meaningful features based on a single tag before extending the approach to incorporate multiple tags in future work. Double-lobed sources also have a distinct morphology with an extended structure and multiple components that may be spatially separated. This can pose a challenge for automated source detection and catalogue pipelines as they could consider the lobes to be independent sources instead of associating them with a single source. This makes double-lobed galaxies a useful morphology for developing and testing automated methods for morphological classification. In particular, it can enable us to test whether automated methods are capable of distinguishing between spatially separated components that are associated with a single source and unrelated radio sources that appear in proximity to each other. Since CNNs can learn overall patterns and relationships between different regions of the training images, they are a suitable candidate for this task. In addition, a key advantage of a tag-based approach is that they can be easily adapted where sources can have their tags be modified or be given new tags where needed. Consequently, combining a CNN with a tagging approach may provide a more efficient and scalable way to identify sources associated with a given morphological tag in large-scale radio continuum surveys.

Machine learning methods have been widely applied in radio astronomy, including for tasks such as source detection, morphological classification, and anomaly detection (\citealp{Ndungu2023}). Previous studies used CNNs to distinguish between FR I, FR II and bent-tailed radio galaxies (\citealp{Aniyan2017}), and to classify compact and extended sources (\citealp{Alhassan2018}, \citealp{Lukic2018}). Subsequent work included the use of region-based CNNs for source detection (\citealp{Wu2019}, \citealp{Lao2023}), capsule networks to preserve spatial relationships between features (\citealp{Lukic2019}), and convolutional autoencoders that learn compact image representations through reconstruction (\citealp{Ma2019}). In addition, other approaches have investigated the use of different data augmentation techniques (\citealp{Maslej2021}), attention mechanisms to help the model focus on the most informative features (\citealp{Bowles2021}), group-equivariant CNNs that account for rotations and reflections (\citealp{Scaife2021}), and transfer learning that reuses knowledge from a previously trained model for a new task (\citealp{Tang2019}, \citealp{Samudre2022}), among others. Beyond supervised methods such as CNNs, unsupervised machine learning methods have been used to explore the morphologies of radio sources and potentially identify sources with rare and usual morphologies (\citealp{Galvin2020}, \citealp{Mostert2021}, \citealp{Alam2025}). More recent studies have examined the application of Bayesian deep learning (\citealp{MohanScaife2024}), self-supervised learning (\citealp{Riggi2024}, \citealp{Slijepcevic2024}, \citealp{BaronPerez2025}), and transformer-based architectures (\citealp{Sanvitale2025}, \citealp{Chen2026}), to name a few. In general, the vast increase in the volume of data from current and next-generation radio surveys is driving an increasing application of machine learning in astronomy, particularly in morphological classification.

The layout of the rest of this paper is as follows: in Section \ref{Data} we provide a brief description of the data products used in this paper, and in Section \ref{method} we outline the image preprocessing steps and the morphological tagging scheme. In Section \ref{model} we outline the data augmentation and optimisation process used to tune the hyperparameters for the CNN model. In Section \ref{results} we discuss the results of the CNN classification and summarise the work in Section \ref{conclusions}.

\begin{figure*}
    \centering
    \begin{minipage}{0.475\textwidth}
        \centering
        \includegraphics[width=\textwidth]{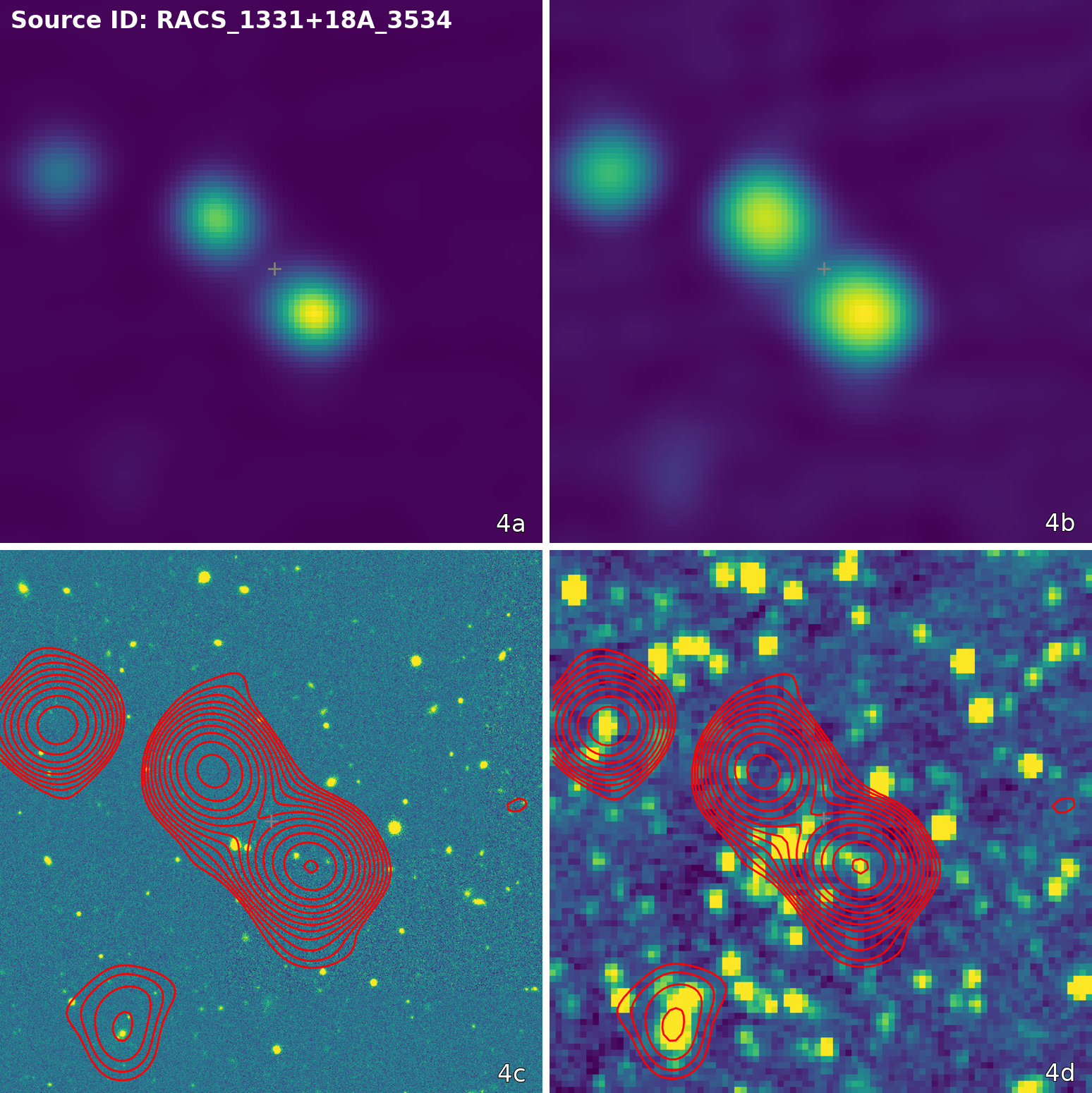}
    \end{minipage}%
    \hspace{0.5em} 
    \begin{minipage}{0.475\textwidth}
        \centering
        \includegraphics[width=\textwidth]{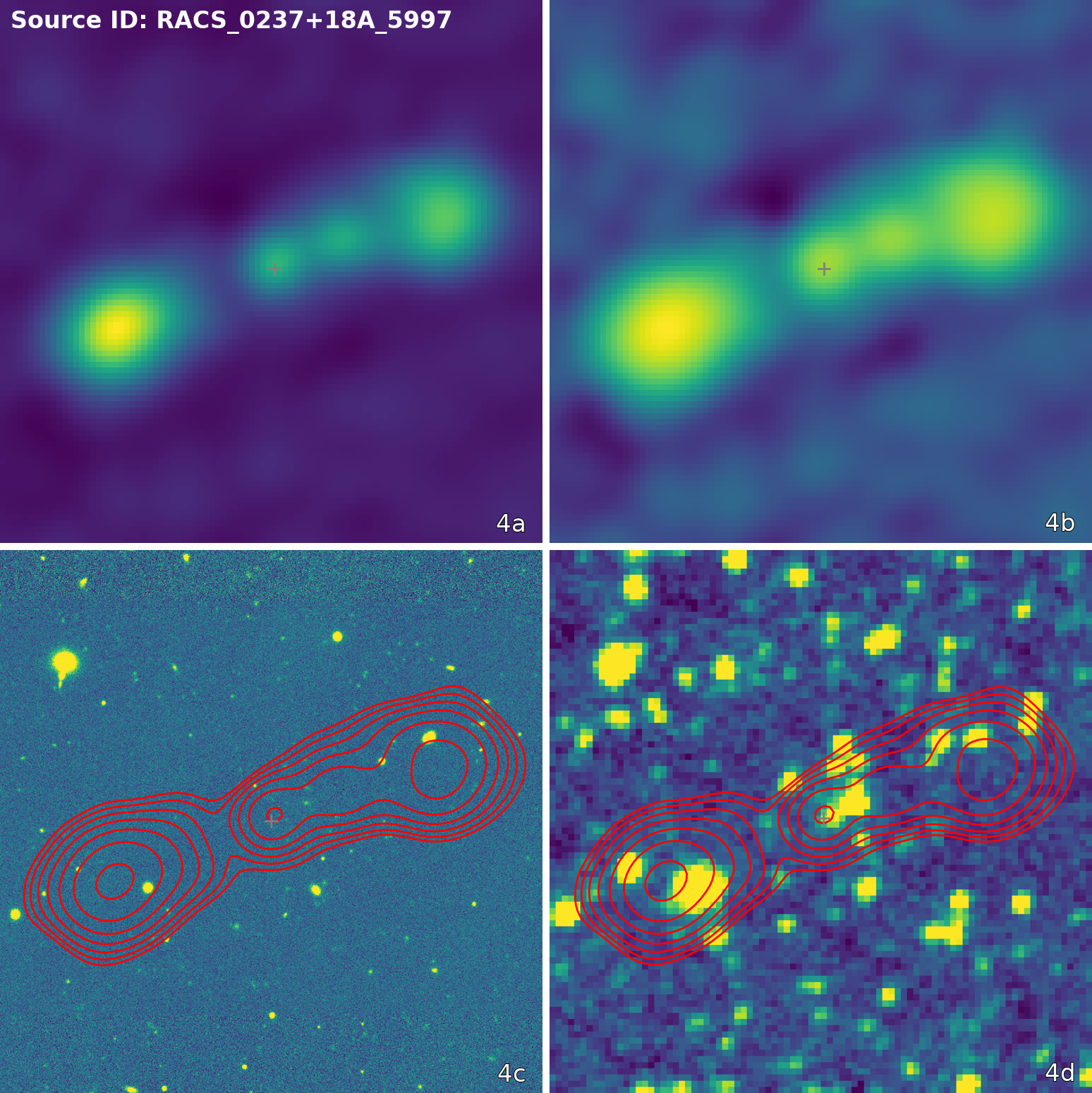}
    \end{minipage}    
    \vskip 0.5em
    \begin{minipage}{0.475\textwidth}
        \centering
        \includegraphics[width=\textwidth]{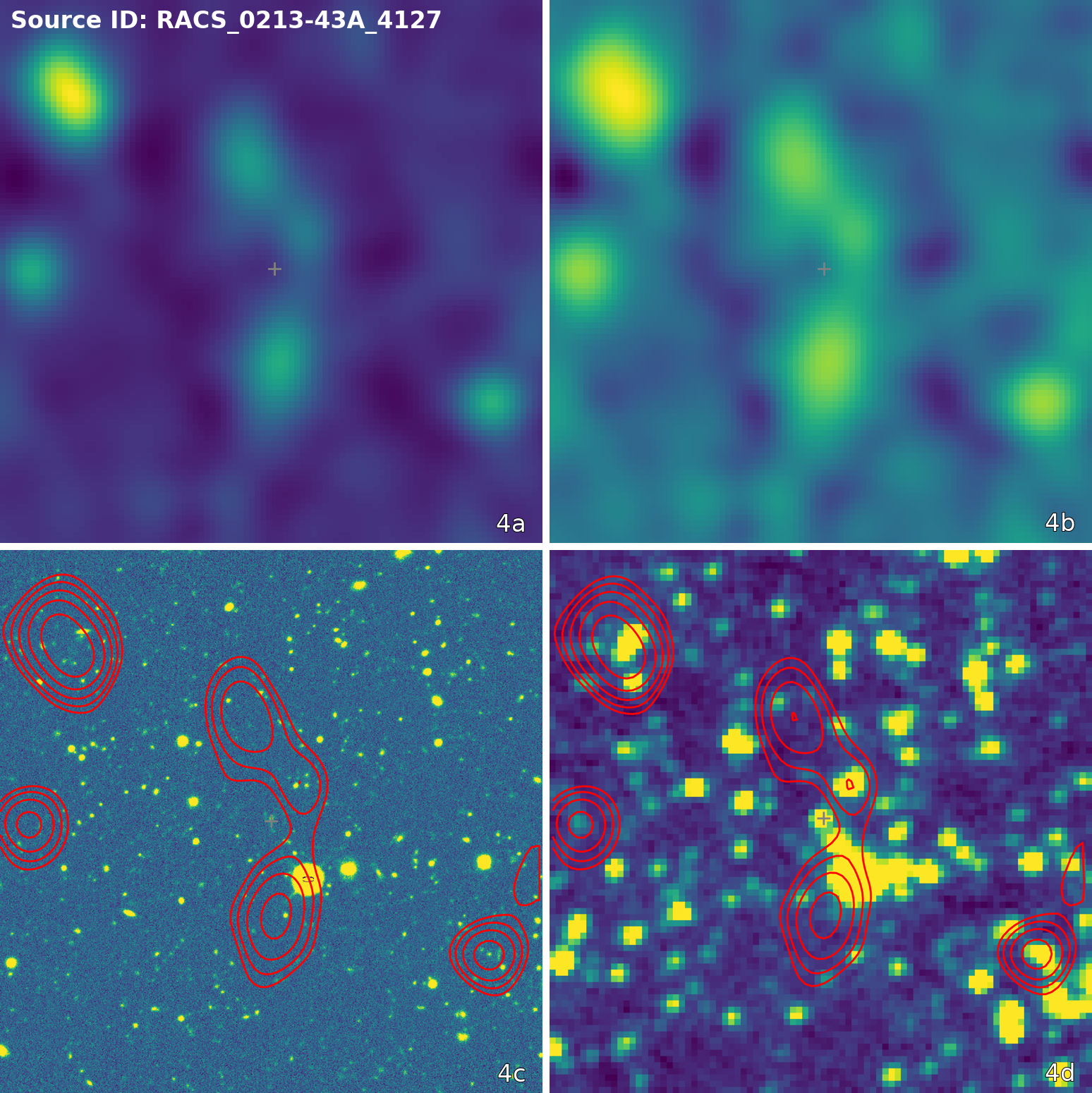}
    \end{minipage}%
    \hspace{0.5em} 
    \begin{minipage}{0.475\textwidth}
        \centering
        \includegraphics[width=\textwidth]{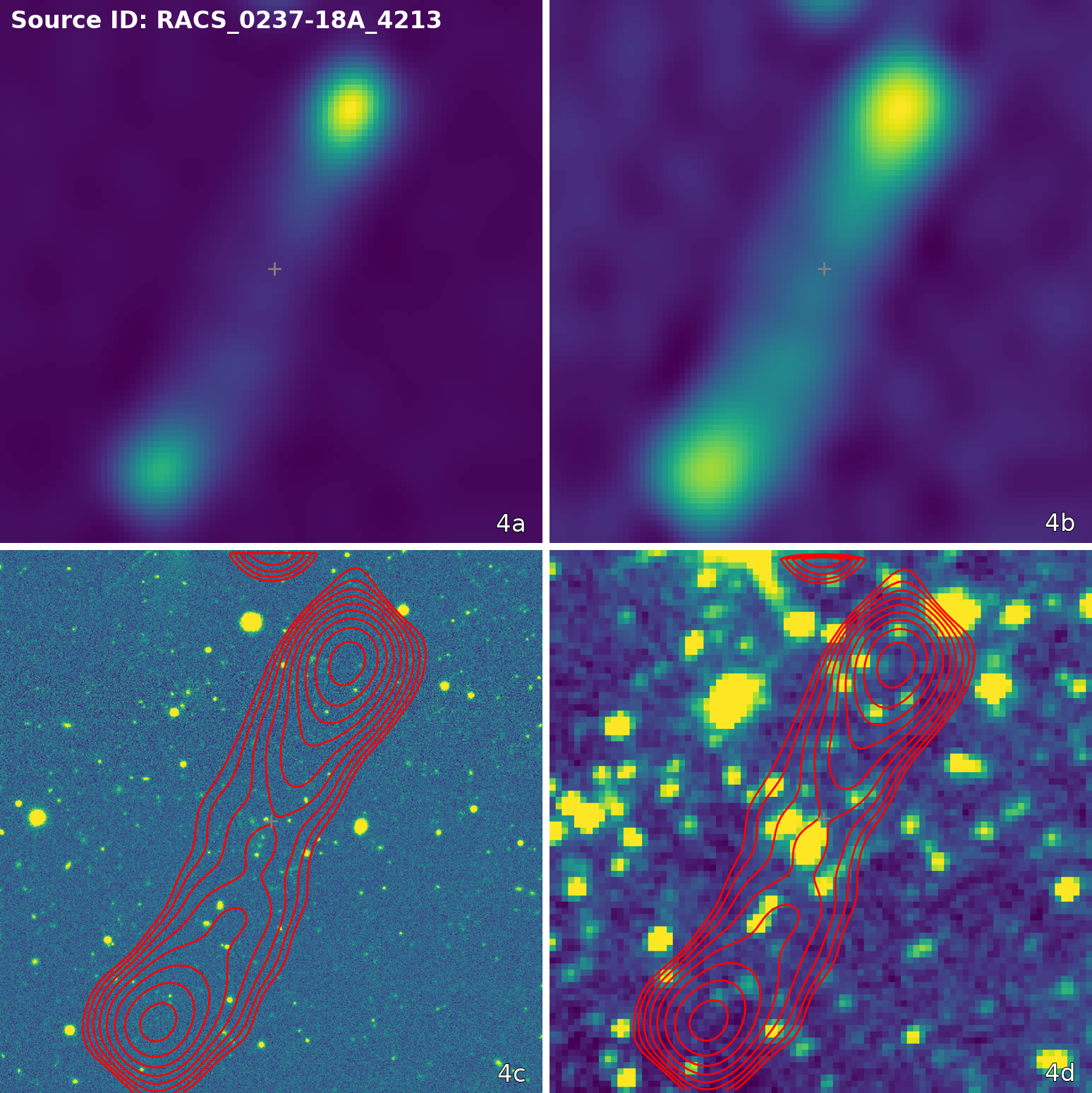}
    \end{minipage}
    \caption[Examples of preprocessed images we use during the Zooniverse tagging process]{A collection of four random examples of the preprocessed image we use during the manual tagging process in the Zooniverse platform. For each example, the top row features the radio source being tagged with linear stretch (top left in panel a) and asinh stretch (top right in panel b). The bottom row shows the optical (bottom left in panel c) and infrared (bottom right in panel d) counterparts centred at the same coordinates. These images can be used to help guide the tagging process. The Source ID of each source in the RACS-Low catalogue is included on the top left corner of each panel.}
    \label{fig:image_tag_example}
\end{figure*}


\section{Data}
\label{Data}


\subsection{RACS-Low}
\label{racs-low}

The survey used in this paper is RACS which was conducted with the full array of 36 antennas of the Australian Square Kilometre Array Pathfinder (ASKAP; \citealp{Johnston2008} telescope (\citealp{McConnell2020}, \citealp{Hale2021}). We specifically use the data products from the first public data release from RACS, RACS-Low, which is made up of 903 tiles south of declinations of +41$\degree$ and covers a total survey area of $34240\,\text{deg}^{2}$. It is centred at 887 MHz, with 15-minute integrations and 288 MHz, and they achieved a nominal sensitivity between 0.25-0.3mJy/beam (\citealp{McConnell2020}, \citealp{Hale2021}). The first Stokes I catalogue from \citet{Hale2021} is derived from 799 tiles which has been convolved to a common resolution of 25 arcseconds. It covers most of the sky in the declination region $\delta = -80$$\degree$ to $+30$$\degree$, excluding the region $|$ b $| < 5$$\degree$ in the Galactic plane. The RACS-Low catalogue consists of approximately 2.1 million radio sources (\citealp{Hale2021}). This includes sources with complex morphologies as identified by our initial work in \citet{Alam2025}. As a result of the relatively sizable and diverse source population, RACS is a suitable testbed for the development of automated methods of morphological classification. In addition, this work will provide a scalable framework for current and next-generation radio continuum surveys including deeper ASKAP surveys, such as EMU which is expected to catalogue tens of millions of radio sources. 

\begin{table*}
  \centering
    \caption{Description of the morphological tags.}
    \begin{tabular}{l|p{0.65\textwidth}}
    \textbf{Tag} & \textbf{Description}\\
    \hline      
    \textbf{core} & bright, well-defined core \\
    \textbf{jet} & well-defined, collimated flow(s) extending from the core \\
    \textbf{tail or plume} & generally faint and extended trailing structures from the source \\
    \textbf{bent or curved} & the jets are curved or bent instead of straight, collimated flows \\
    \textbf{double-lobed} & two distinct radio lobes are present (can also include sources with more than two lobes, for example double-double sources with four lobes)\\
    \textbf{edge-brightened} & the intensity / brightness peaks further away from the centre of the source, if the source has visible lobes then this can also show hotspots in the lobes \\
    \textbf{centre-brightened} & the intensity / brightness peaks near the centre of the source and decreases towards the edges \\
    \textbf{asymmetric} & asymmetric or non-uniform structure, for example asymmetry in brightness or size or alignment \\
    \textbf{diffuse or amorphous emission} & region(s) of diffuse or amorphous emission without any discernible structure \\
    \textbf{multiple structures} & presence of separate features or structures, for example cores or lobes or emission regions from other separate sources, etc.\\
    \textbf{uncertain} & classification is ambiguous due to confusing morphology, low confidence in other tags, unclear source selection, faint features/structures, high noise or other image quality issues\\
    \hline
  \end{tabular}
  \label{tab:tag_description}
\end{table*}

\subsection{Optical and Infrared Data}
\label{optical-infrared-data}

Multi-wavelength imaging data, such as optical and infrared, can serve as references when classifying radio source morphologies as the image cutouts can help identify the potential host galaxies of the radio sources, particularly when tagging double-lobed radio sources. Identifying potential hosts of double-lobed sources can help differentiate between true sources and two unrelated sources that happen to be in close proximity or in chance alignment in the image cutouts. However, in some cases the core is faint or absent in the radio data. We overlay radio contours on optical and infrared data and identify the potential host on the basis of its relative position to the radio lobes, where the core is generally located around the midpoint between the lobes. Optical data can be useful for locating potential hosts because they reveal emission from the stellar components in the host galaxy, which can help distinguish the source of the radio emission. Infrared data can further support host identification by enabling the detection of galaxies that are either faint or obscured in the optical. We use a combination of the two surveys where available to help guide the morphological tagging process. 

We use optical data from Legacy Survey Data Release 10 (DR10), part of the DESI Legacy Imaging Surveys (\citealp{LegacyOverview}). The DESI Legacy Imaging Surveys consist of data from three projects: the Dark Energy Camera Legacy Survey (DECaLS; \citealp{DECALS2016}), Mayall z-band Legacy Survey (MzLS; \citealp{MZLS2016}), and Beijing-Arizona Sky Survey (BASS; \citealp{Bass2017}). It achieves median $5\sigma$ point-source depths of around $\sim$23.95, 23.54 and 22.50 AB mag in the $g$, $r$, and $z$ bands respectively for DECaLS, 23.65 and 23.08 in the $g$ and $r$ bands for BASS, and 22.60 in the $z$ band for MzLS, enabling it to reliably detect the faint optical counterparts to radio sources. In addition, DR10 includes data from Dark Energy Camera (DECam) observations from several other non-DECaLS surveys, including the Dark Energy Survey (DES; \citealp{DES2016}), DECam Local Volume Exploration Survey (DELVE; \citealp{DELVE2021}) and the DECam eROSITA Survey (DeROSITA) Survey (\citealp{derosita2025}). The surveys combine to offer nearly uniform coverage of the sky such that DR10 maps up to $20000\,\text{deg}^{2}$ of the extragalactic sky and provides deep, calibrated imaging in the $g$, $r$, $i$, and $z$ bands. 

We obtain infrared data from unWISE NEO7 coadds (\citealp{unwise}), part of the unWISE project (\citealp{Schlafly2019}) that reprocesses imaging from the Wide-field Infrared Survey Explorer (WISE; \citealp{WISE2010}) which mapped the entire sky with several passes and NEOWISE missions (\citealp{neowise2014}) at native resolution. The unWISE catalogue is capable of detecting sources at $5\sigma$ that are approximately 0.7 magnitudes fainter than the original AllWISE catalogue. The unWISE NEO7 dataset includes coadded full-sky images in the W1 (3.4 {\textmu}m) and W2 (4.6 {\textmu}m) bands, and incorporates data from all publicly available WISE and NEOWISE exposures through mid-2021. WISE has better sensitivity in the W1 band than in the W2 band, which enables it to better detect faint objects. As such, we specifically use data from the W1 band in our work.


\section{Image Preprocessing and Annotation}
\label{method}


\begin{figure*}
\centering

\begin{subfigure}[t]{0.30\textwidth}
\centering
\includegraphics[width=0.92\linewidth]{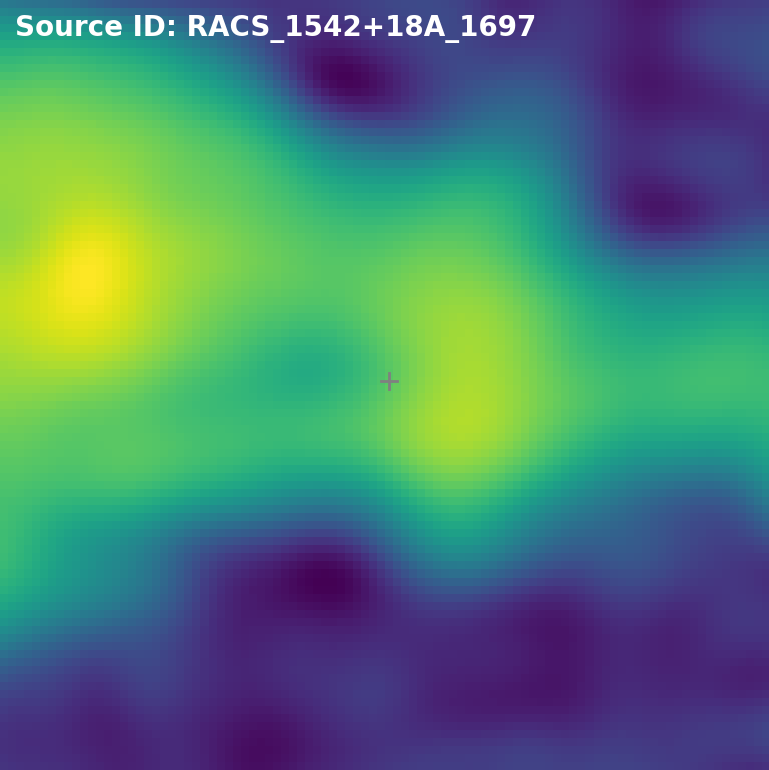}
\caption*{\centering Tags: diffuse or amorphous emission}
\end{subfigure}\hfill
\begin{subfigure}[t]{0.30\textwidth}
\centering
\includegraphics[width=0.92\linewidth]{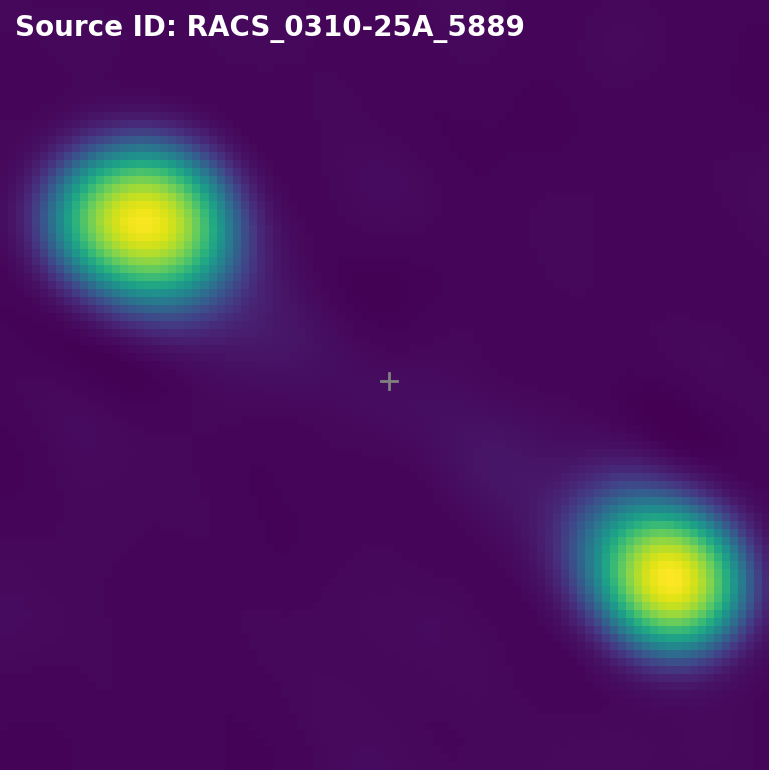}
\caption*{\centering Tags: double-lobed, edge-brightened}
\end{subfigure}\hfill
\begin{subfigure}[t]{0.30\textwidth}
\centering
\includegraphics[width=0.92\linewidth]{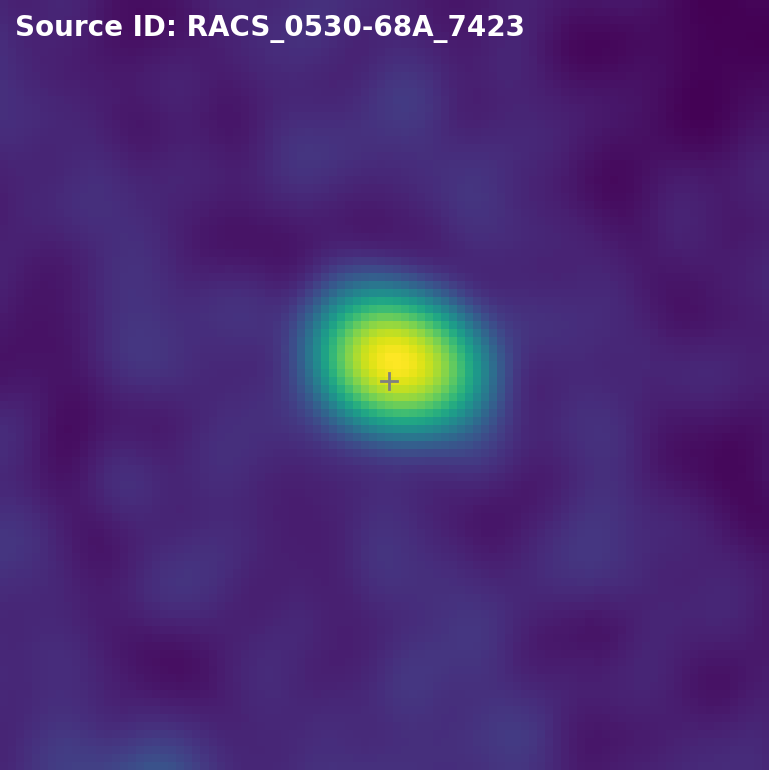}
\caption*{\centering Tags: core}
\end{subfigure}

\vspace{0.75cm}

\begin{subfigure}[t]{0.30\textwidth}
\centering
\includegraphics[width=0.92\linewidth]{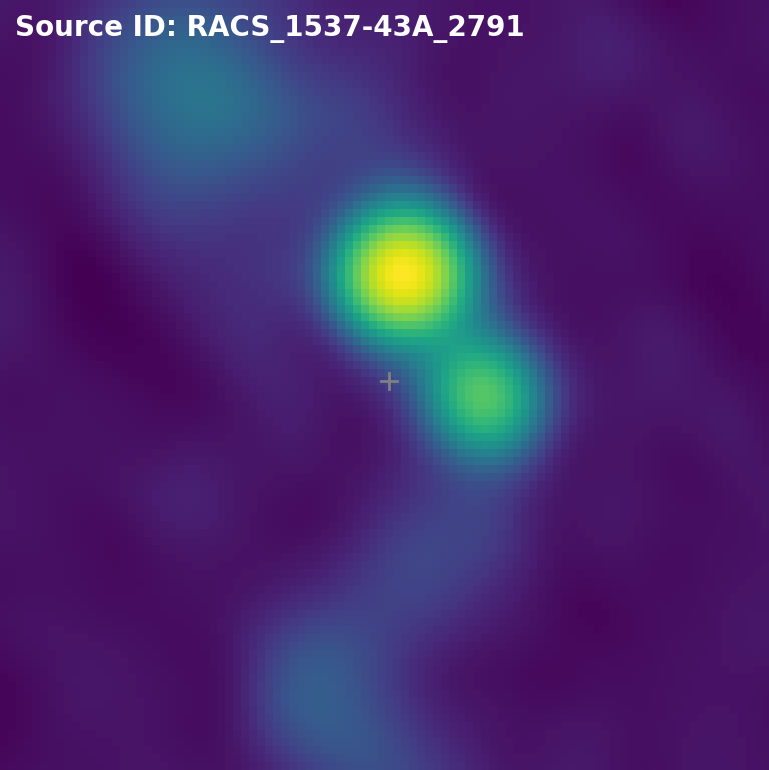}
\caption*{\centering Tags: double-lobed, tail or plume, edge-brightened, bent or curved}
\end{subfigure}\hfill
\begin{subfigure}[t]{0.30\textwidth}
\centering
\includegraphics[width=0.92\linewidth]{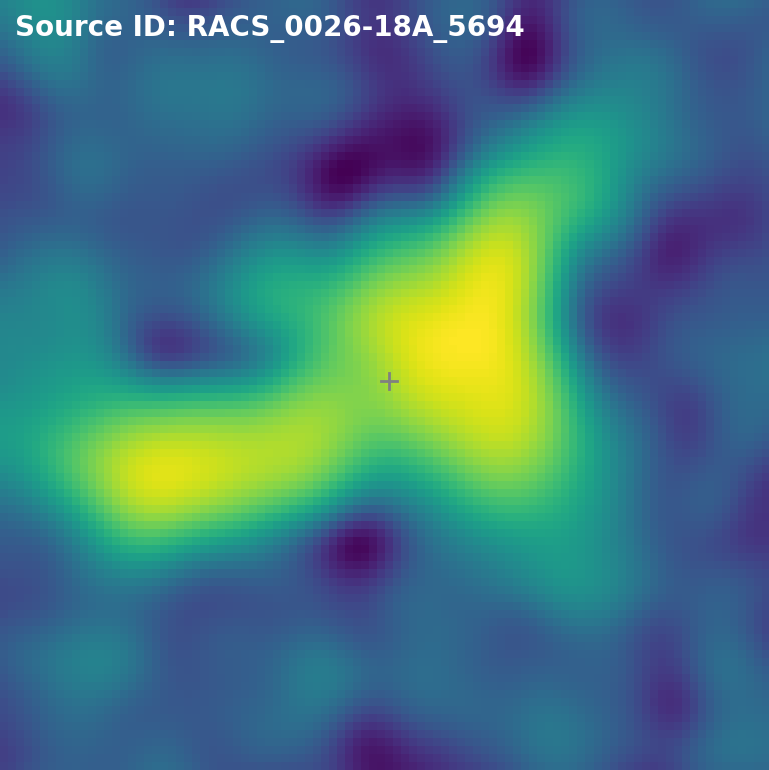}
\caption*{\centering Tags: uncertain}
\end{subfigure}\hfill
\begin{subfigure}[t]{0.30\textwidth}
\centering
\includegraphics[width=0.92\linewidth]{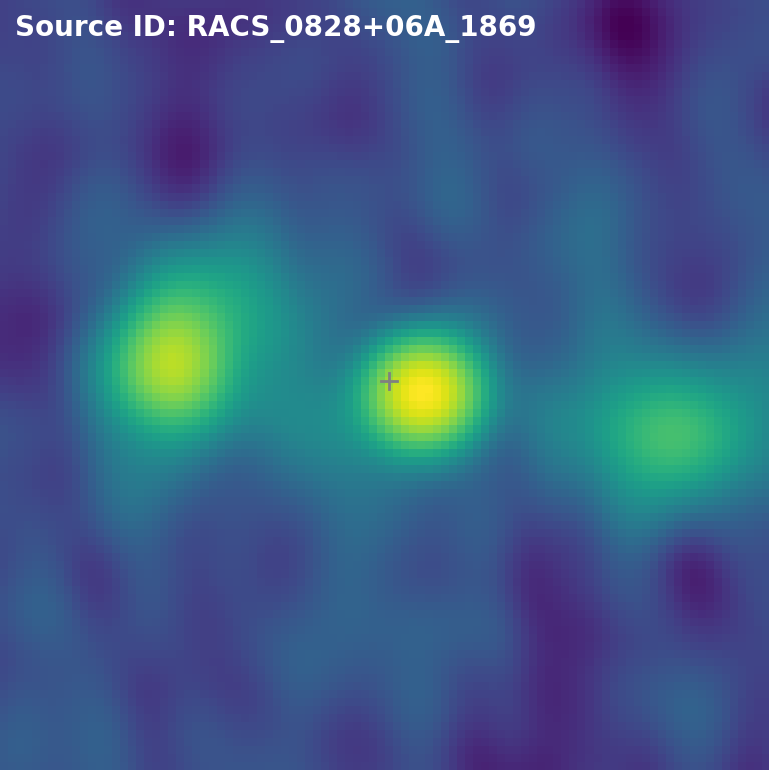}
\caption*{\centering Tags: core, double-lobed, centre-brightened}
\end{subfigure}

\vspace{0.75cm}

\begin{subfigure}[t]{0.30\textwidth}
\centering
\includegraphics[width=0.92\linewidth]{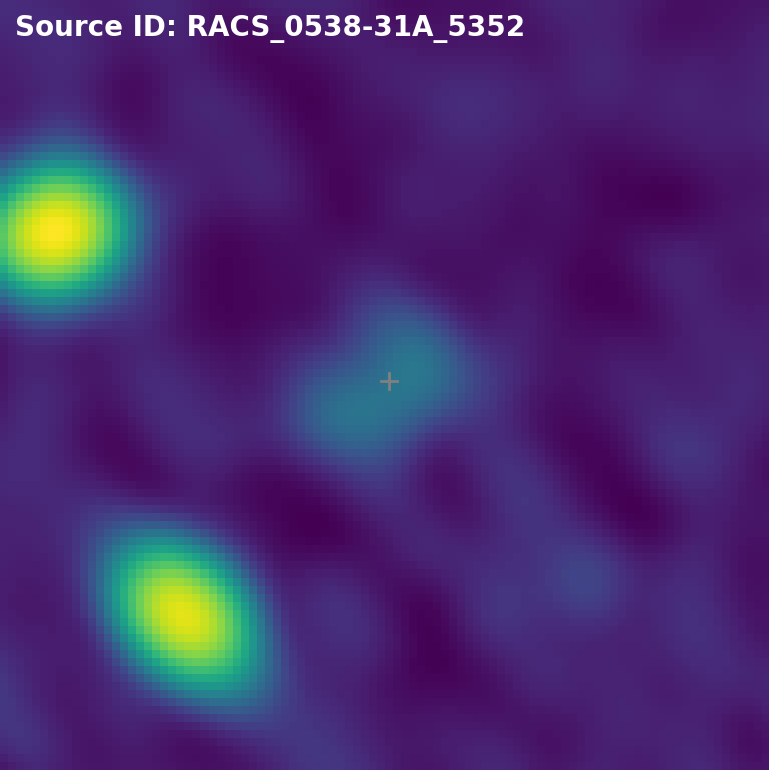}
\caption*{\centering Tags: multiple sources}
\end{subfigure}\hfill
\begin{subfigure}[t]{0.30\textwidth}
\centering
\includegraphics[width=0.92\linewidth]{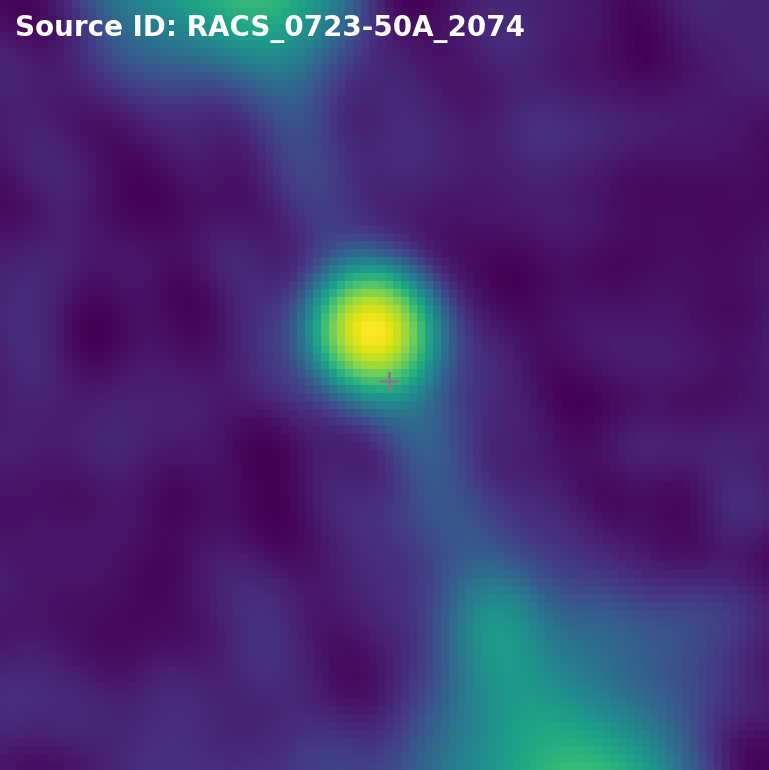}
\caption*{\centering Tags: core, double-lobed, jet, centre-brightened}
\end{subfigure}\hfill
\begin{subfigure}[t]{0.30\textwidth}
\centering
\includegraphics[width=0.92\linewidth]{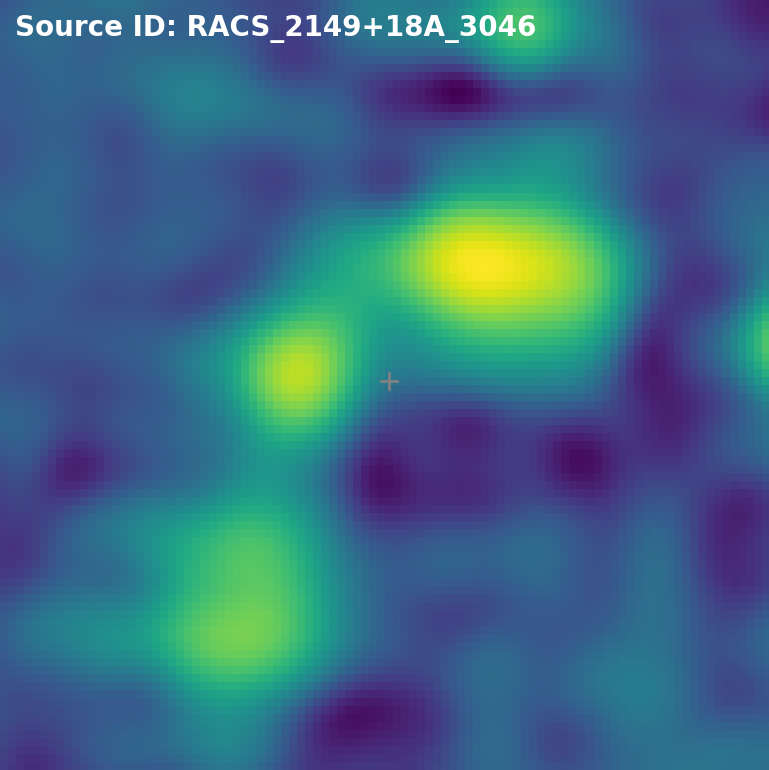}
\caption*{\centering Tags: core, double-lobed, bent or curved, edge-brightened}
\end{subfigure}

\caption[Examples of sources and their assigned morphological tags]{Examples of sources and their assigned morphological tag from the list in Table \ref{tab:tag_description} based on visual inspection. As seen, some sources can have multiple tags where appropriate.}
\label{fig:tag_examples}
\end{figure*}

\subsection{Image Preprocessing}
\label{preprocessing}

We reuse the RACS image cutouts from our earlier work (\citealp{Alam2025}; please refer to the paper for more details on how the cutouts were obtained). The first step is to identify the image cutouts with `Not a Number' (NaN) pixel values which represent undefined numerical values and generally arise due to missing or invalid data in the survey images. We use the information of valid pixels surrounding the NaN pixel values to replace them, as this will help ensure that additional artifacts are not being introduced. We assume a normal distribution with the mean and standard deviation of the pixels around NaN and use a random pixel value from this to replace the missing and invalid pixels similar to the work of \citet{Galvin2019}. We use a non-linear scaling such as asinh scaling (\citealp{Lupton2004}) to ensure that faint emissions are visible without over-saturating any bright regions, and then normalise them from 0 to 1. We do not apply any other additional image preprocessing, masking, or source extraction to the radio image cutouts. We visually inspect these radio image cutouts and manually label the source at the centre (or closest to the centre if there is no source at the centre) from a list of pre-determined tags which capture the presence or absence of morphological features such as jets or lobes, before subsequently training a CNN on the images and tags. This will remove any potential biases that could be introduced through image preprocessing and potentially allow the model to develop robustness against noise and artifacts in the original survey data.

In addition to the radio observations from RACS-Low, we incorporate the corresponding optical cutouts from Legacy Survey DR10 (\citealp{LegacyOverview}) and infrared cutouts from unWISE NEO7 (\citealp{unwise}) where available, on which we overlay the radio contours. Optical cutouts are available for 2,265 sources, whereas infrared cutouts are available for all 3,252 sources in our data. We combine these cutouts for each source in our sample for the tagging process and upload them to the Zooniverse\footnote{\url{https:// www.zooniverse.org}} portal, a citizen science platform. Although Zooniverse is typically used for citizen science projects, we use the platform because of its functional and flexible interface for high-volume image uploads and visual annotations. Figure \ref{fig:image_tag_example} shows four random examples of the images as seen on the platform during the tagging process. The top row features the radio source that is being tagged. The image on the top left (panel a) uses a linear stretch so its pixel values are mapped directly to intensity. The image on the top right (panel b) applies an asinh stretch which enhances the faint details by compressing the brighter regions while highlighting the lower-intensity features. The optical and infrared cutouts with radio overlays are given in the bottom left (panel c) and bottom right (panel d) respectively.

We base the primary tagging decisions solely on the radio cutout and the criteria outline in Table \ref{tab:tag_description}, but use optical and infrared data as references to help guide the tagging process. The optical and infrared data are included (where available) to provide additional clues or context and support the tagging decisions, especially in resolving ambiguous cases. For example, if we detect an optical or infrared core in the same space as a visible radio core or where we would expect a radio core to be, then that can be confirmed as a possible host galaxy for a given double-lobed source. In cases where there were multiple radio components in close proximity, the multi-wavelength data can help us determine if these components are part of the same source or unrelated structures. For example, in the first source example in Figure \ref{fig:image_tag_example}, we see in panels 1a and 1b that the radio contours have identified four sources of emissions. However, the optical and infrared data (in panels 1c and 1d respectively) show that the emissions in the top left and bottom left of the image are very likely to be unrelated to the main structure at the centre of the image. Moreover, we see a candidate host in the centre of the two lobes in the infrared and this further confirms that this is a potential double-lobed radio source. 

\subsection{Morphological annotation of the sources}
\label{tagging}

In radio astronomy, there is a wide range of galaxy morphology classes (for example, FR I, FR II, WAT, NAT, X-shaped, etc.) due to the diverse nature of radio galaxies. There are various classes used in radio astronomy classification, however there is no specific universally agreed upon classification scheme that captures the wide diversity of radio galaxy morphologies observed. As such, classifying source morphologies can be a complicated and inconsistent process across different studies. \citet{Rudnick2021} proposed a scheme in which instead of dividing observed galaxies into separate morphological classes, we annotate or tag sources based on the presence (or absence) of certain morphological features using well-defined criteria. Sources can have multiple tags, and these tags can be combined to form specific morphological classes if needed, and also allow for analysis with individual features. This creates a more cost-effective and simpler method of labelling, and these tags can be updated with new information from different surveys or if the criteria themselves are updated. The tags used in this paper are as follows: core, jet, tail or plume, bent or curved, double-lobed, edge-brightened, centre-brightened, diffuse or amorphous emission, asymmetric, multiple structures, and uncertain. These tags were decided based on a preliminary visual inspection of around 10\% of the sources in the data. The aim was to create tags that will be able to encompass many of the features seen during the preliminary inspection while still being a feasible and efficient for manual tagging. The descriptions of each tag, as well as the number of sources assigned to each, are given in Table \ref{tab:tag_description}, and these descriptions are used to guide the tagging process for all sources on the Zooniverse portal. 

The manual tagging scheme in which sources are assigned tags based on specific morphological features rather than more broad class categories (such as FR I, FR II, X-shaped, etc.) introduces subjectivity in our work. Moreover, differences in the brightness or asymmetry in the source, multiple structures being present in the cutout, a given source being larger than the cutout size, or a high signal-to-noise ratio can lead to ambiguities in the tags. We try to mitigate this by outlining a clear and consistent criteria for each of the tags and incorporating the multi-wavelength data when needed. In addition, we capture ambiguous or borderline cases with the `uncertain' tags, taking into account this relatively lower confidence. Due to this subjectivity, where the tags are based on the criteria set in this paper and the interpretation of the authors, these tags may not be transferable to other surveys. A catalogue of multi-tagged sources will be made available on the CDS VizieR portal.  

\section{Model Building and Training}
\label{model}

\subsection{Convolutional Neural Network}

\begin{table}
\centering
\caption{Dataset summary of the augmentation process for the `double-lobed' tag. We augment the data by rotating each image in increments of $45\degree$ from $45\degree$ to $315\degree$ and applying one horizontal flip. This process results in nine different image versions for each source along with the original.}
\begin{tabular}{|l|c|}
\textbf{Property} & \textbf{Value} \\
\hline
Original Training Sample & 1,655 sources\\
Training Sample (after augmentation) & 14,895 sources \\
Validation Sample & 710 sources \\
Test Sample & 592 sources \\
Augmentation Factor & 9 \\
Image Size & 96 x 96 pixels \\
Class Balance (Train) & 9,747 positive / 5,148 negative \\
Class Balance (Validation) & 465 positive / 245 negative \\
Class Balance (Test) & 388 positive / 204 negative \\
\hline
\end{tabular}
\label{tab:data_summary} 
\end{table}

\begin{table*}
  \centering
  \small
  \caption{The set of hyperparameters tuned during the Optuna optimisation process, their descriptions and the range of values tested as defined in the search space} 
  \begin{tabular}{p{3cm}|p{8cm}|p{5cm}}
  \textbf{Hyperparameter} & \textbf{Description} & \textbf{Search space} \\
  \hline  
  \textbf{n\_conv\_blocks} & number of convolutional blocks or stages in the CNN, where each block has a series of operations: convolution, batch normalisation, ReLU, max pooling & $2, 3, 4, 5$ \\
  \textbf{n\_conv\_per\_block} & number of convolution layers in each block before the pooling stage & $1, 2, 3$ \\
  \textbf{n\_filters} & base number of filters or channels in the first convolutional block & $16$, $32$, $64$, $96$, $128$, $256$, $384$\\
  \textbf{scale\_filters} & if set to True, then the number of filters doubles with each subsequent block starting from the base number in the first block, if False then each block has the same number of filters & True, False\\
  \textbf{fc\_layers} & number of dense or fully connected layers the flattened feature maps are passed through after the convolutional blocks & $1, 2, 3$\\
  \textbf{fc\_size} & width of each dense layer & $64$, $96$, $128$, $256$, $384$, $512$, $1024$, $2048$\\
  \textbf{kernel\_size} & size of the sliding window which is used to detect patterns & $3\times3, 5\times5, 7\times7$\\
  \textbf{dilation\_rate} & spacing between the kernel elements used on the last convolution in the final block, with a default value of 1 where higher rates allow the layer to increasing the receptive field without adding parameters & $1, 2, 3$\\
  \hline
  \textbf{wd} & L2 weight decay or kernel regularisation which penalises large weights to reduce overfitting & $10^{-6} - 10^{-2}$\\
  \textbf{dropout} & fraction of neurons randomly dropped during training and applied after dense layers & $0.1 - 0.5$\\
  \textbf{conv\_dropout} & if this is set to True it allows the same dropout rate within the convolution blocks after pooling & True, False\\
  \hline
  \textbf{lr} & sets the learning rate which controls each parameter update size during training & $10^{-5} - 10^{-2}$\\
  \textbf{lr\_decay} & learning rate schedule strategy which sets whether or not the rate stays constant (`none') or decays over time (`exp') & none, exp\\
  \textbf{decay\_steps} & number of training updates or steps between each learning rate reduction (only active when using exp decay) & $500 - 2000$\\
  \textbf{decay\_rate} & fraction by which the learning rate is reduced after a certain number of updates which is set by decay\_steps (only active when using exp decay) & $0.85 - 0.99$\\
  \textbf{batch\_size} & the number of images processed per update during training & $16, 32, 64$\\
  \hline
  \end{tabular} 
\label{tab:cnn_optuna_params} 
\end{table*}

A Convolutional Neural Network (CNN) is a supervised machine learning algorithm that extracts and learns features or patterns in image data, such as edges, shapes, textures, etc., and as such can be used for image classification (\citealp{CNN}, \citealp{CNN2}). They can be comprised of different types of layers such as convolutional layers, pooling layers, and fully-connected layers (\citealp{cnnoshea}). The first layer is the convolutional layer which uses filters to detect and learn different visual features in the images through a series of convolutional operations and activation functions which introduce non-linearity. These learnt features are then downsampled through pooling layers which helps to reduce the dimensionality of the images and retain only the important information. These steps can be repeated multiple times in order to extract and learn more abstract representations present in the input data, which are then flattened and passed into the fully-connected layers at the end. The fully-connected layers combine the learnt features and the final output layer makes predictions or classifications based on the interpretation of the learnt features (\citealp{Krizhevsky2012}). 

A typical CNN architecture consists of several components that are governed or controlled by different hyperparameters. Examples of crucial hyperparameters include the number of convolutional layers in each convolutional block which impacts the level of complex and abstract features the model can learn by increasing the depth and receptive field, the kernel size that determines the scale of the features being learnt, the learning rate that affects how quickly the CNN adjusts its weights during training, and the dropout which is a regularisation technique that prevents overfitting by randomly dropping a fraction of neurons during training so as to prevent the model from relying too much on specific features (\citealp{Hinton2012}). These hyperparameter values and their combinations can therefore impact how well the model learns from the input data, and optimising them is a crucial step in ensuring the model performs well. In addition, the depth of the network, receptive field, regularisation techniques, and other trainable parameters can determine the complexity of the model and the features that it can represent.

Due to CNN's ability to learn from visual and spatial information, they can be effectively used in astronomy, especially to identify and classify different morphological features. \citet{Aniyan2017} used a CNN to classify radio sources from the Faint Images of the Radio Sky at Twenty Centimeters (FIRST; \citealp{FIRST}) into FR I, FR II, and bent-tailed morphology classes. They adapted their architecture from AlexNet (\citealp{Krizhevsky2012}) a deep neural network created for image classification tasks. Given the relatively small number of sources in their dataset they augmented their training data to increase data variability and used sigma-clipping to preprocess the images, and had a success rate of approximately 95$\%$ depending on the morphology presented, with bent-tailed radio galaxies being the most identifiable. Their work demonstrated the effectiveness of CNNs for classifying radio morphology but it also highlighted a common issue where complex deep networks need a substantially large number of labelled training samples. 

\citet{Lukic2018} used CNNs trained on radio sources from Radio Galaxy Zoo (RGZ) to classify sources into compact and different classes of extended sources and achieved a 94.8$\%$ accuracy rate. They found that their relatively compact architecture with three convolutional layers and two fully-connected layers performed well for binary and multi-class classifications with accuracies over 90\% for both cases. Their work also notes that using augmented data in addition to the original data significantly improved the model performance, however using sigma-clipping to remove noise from the images provided little benefit. \citet{Alhassan2018} developed the FIRST classifier, a CNN trained on FIRST data which similarly uses three convolutional layers and two fully-connected layers to automate the morphological classification of radio sources into compact and extended classes (FR I, FR II, Bent) and achieved an accuracy of 97$\%$ and a recall of 98$\%$. 

The depth of the CNN architecture was further explored by \citet{Lukic2019} who compared the performances of four-layer and eight-layer convolutional networks with capsule networks when classifying unresolved, FR I, and FR II radio sources. They found that the eight-layer convolutional network has a slight improvement in accuracy over the four-layer network but they both outperform the capsule network. Their work also shows that using pooling layers stacked between convolutional layers improves performance and makes the model less sensitive to small variations within a morphological class as well as noise. \citet{Becker2021} conducted a systematic comparison of several CNN architectures that are used for the classification of radio galaxies. Their work found that increasing the architectural and computational complexity does not necessarily cause a corresponding increase in the classification performance. In addition, they found that increasing the model complexity in terms of depth and parameter count need to take into consideration the size and diversity of the training data available otherwise there is a risk of overfitting.

The limited availability of labelled radio sources means that transfer learning is a potential option. \citet{Tang2019} used a CNN to explore how transfer learning can be used to improve cross-survey identification ability and found that models that were pre-trained on higher resolution surveys such as FIRST can improve performance when applied to lower resolution data such as NVSS, whereas the opposite can reduce performance. This is important because it demonstrates that transfer learning is a viable option however the differences between survey features such as angular resolution and sensitivity must be taken into account.

In addition, CNNs have also been used for other related radio astronomical tasks. For example, \citet{Wu2019} trained a CNN named Classifying Radio sources Automatically with Neural Networks (ClaRAN) on RGZ data which combines classification with localisation where ClaRAN is able to identify and associate discrete and extended components of radio sources with accuracy of $\geq$90$\%$. \citet{Lao2023} developed a radio source detector, referred to as HeTu-v2, which combines Mask Region-based Convolutional Neural Networks (Mask R-CNN) and Transformer architectures and is able to perform segmentation and classification of FIRST radio sources into different morphological classes, achieving high accuracy and creating a morphological catalogue in the process. 



Although we use multiple tags as part of our manual annotation process, we train a CNN solely on the `double-lobed' tag. This simplifies the classification problem into a binary classification, which saves computational time and resources, and allows for more targeted and efficient hyperparameter tuning. However, we note that despite the distinct morphological structures of double-lobed radio galaxies, they can still be difficult to classify as their lobes can be misclassified as separate sources if their radio core is faint or not visible.

\subsection{Data Augmentation}
\label{dataaugmentation}

Before augmenting our data, we drop all sources that were tagged as solely `uncertain' which amounts to 295 sources. These sources are excluded because the cutouts lacked other tags due to poor image quality or a morphology that is overly ambiguous. Our dataset for training and testing the CNN consists of the remaining 2,957 sources. The dataset is split 80-20 into training / validation and test samples with 2,365 sources in the training / validation sample and 592 sources in the test sample. We use a further 70-30 split on the training / validation data to split them into separate training and validation samples, with 1,655 sources in the training and 710 sources in the validation (Table \ref{tab:data_summary}). We apply data augmentation only to the training set in order to increase the variability of the inputs by creating different variants of the original images, while the validation and test sets remain clean to ensure there would be no additional bias or data leakage. The augmentation pipeline consists of loading the original radio cutout images of 96$\times$96 pixels in greyscale, where each image has corresponding tags indicating whether we observed the presence or absence of a double-lobe. For each training image, we apply the following strategies: rotate the image in increments of $45\degree$ from $45\degree$ to $315\degree$ which produces seven rotated variants of each image (here the original unrotated image serves as $0\degree$ and $360\degree$), and apply one horizontal flip. Along with the original image, this augmentation creates nine different image versions for each source and results in 14,895 sources in the final training sample. The augmentation factor of 9 increases the diversity of the training data and this will help the model learn how to better generalise to unseen data and potentially mitigate overfitting. In addition, the orientation of a radio source on the sky is random, and as such incorporating rotation and flipping augmentations will promote invariance to these transformations into the training process and as such will aid the CNN to identity double-lobed sources regardless of their orientation or symmetry. 

The augmentation process preserves the original class imbalance between the two classes and has 9,747 double-lobed and 5,148 non double-lobed sources in the training set, and this helps ensure that no new biases are introduced that can affect the performance of either class. The validation sample consists of 465 double-lobed and 245 non double-lobed sources, while the test sample consists of 388 double-lobed and 204 non double-lobed sources. An important caveat to consider is that the dataset has a moderate class imbalance where the double-lobed sources comprise approximately two-thirds of the total samples in all three datasets, with the rest being the non double-lobed sources. This imbalance can potentially skew the results of the CNN training as it can introduce a bias towards the majority class and under-represent the minority class. As a result, the model might achieve high accuracy by over-predicting the majority class. In order to mitigate this, we incorporate other evaluation strategies in addition to accuracy in Section \ref{results}. We specifically utilise four common performance metrics to evaluate the classification results: accuracy, precision, recall, and the F1 score. Accuracy shows the overall correctness by giving the percentage of true predictions made by the model. Precision is the measure of how many of the predicted positives were correct. The recall metric measures how many of the actual positive cases were identified by the model. The F1 score is a balanced metric which is the harmonic mean of both precision and recall and gives a single value for predictive performance. Additional metrics that are useful include support, macro average and weighted average. Support gives the number of samples in each class, the macro average computes the unweighted average of a given metric across the different classes, whereas the weighted average accounts for class imbalance while computing the average. 

\[\text{Accuracy} = \frac{TP + TN}{TP + TN + FP + FN}\]
\[\text{Precision} = \frac{TP}{TP + FP}\]
\[\text{Recall} = \frac{TP}{TP + FN}\]
\[\text{F1 Score} = 2 \cdot \frac{\text{Precision} \cdot \text{Recall}}{\text{Precision} + \text{Recall}}\]

\begin{figure}
    \centering
    \includegraphics[width=1\columnwidth]{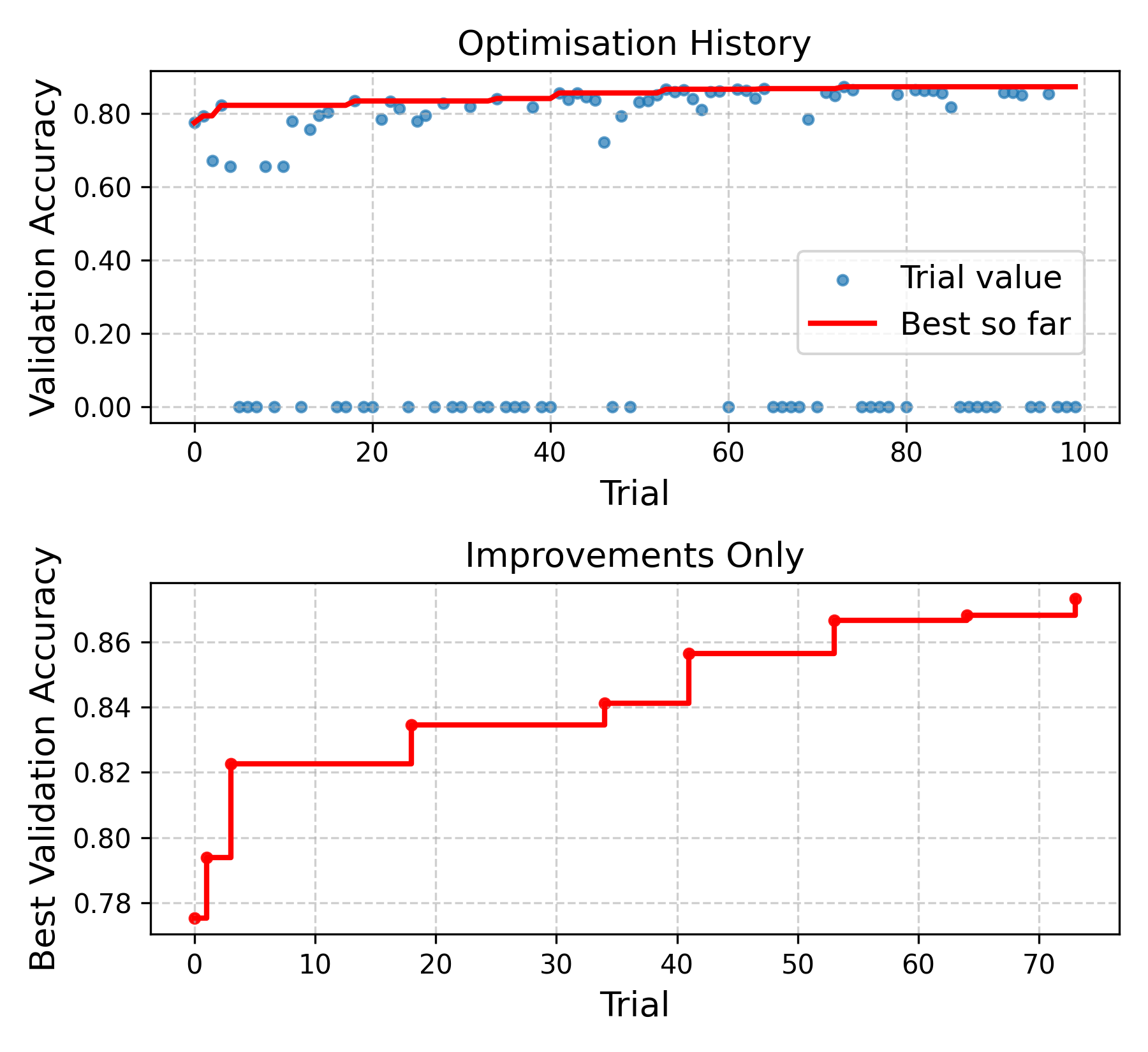}
    \caption[Optimisation history showing the validation accuracy through the different trials]{Progression of the objective value, i.e. the validation accuracy, across the trials during the optimisation process. The top panel shows performances from all trials with the blue points representing the validation accuracy of each trial. The red line shows the best validation accuracy to date and we see that the validation accuracy increases as the trials continue. The bottom panel highlights the trials that improved the best accuracy score and show that the performance increased rapidly in the early stages and was then followed by smaller improvements.}
    \label{fig:opt_history}
\end{figure}

\begin{figure*}
    \centering
    \includegraphics[width=0.9\textwidth]{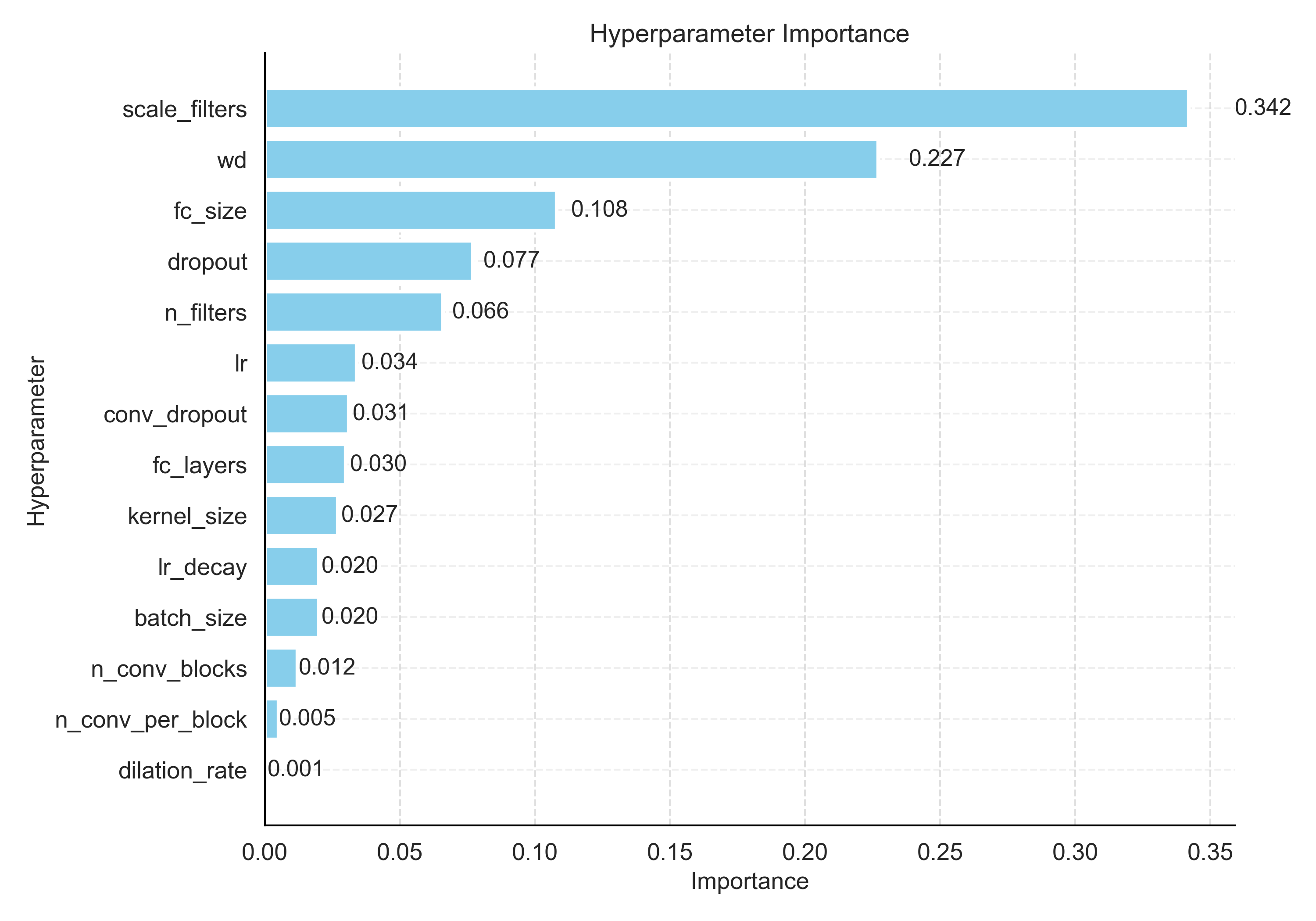}
    \caption[Hyperparameter importance ranking as per the optimisation process]{Ranking the hyperparameters to show which has the most impact on maximising the objective value, i.e. the validation accuracy of the model, during the optimisation process.}
    \label{fig:hyperparameter_importance}
\end{figure*}

\subsection{Optimisation and Hyperparameter Tuning}

We use Optuna, an automatic hyperparameter optimisation process for machine learning (\citealp{Optuna}), to develop the CNN architecture. Optuna runs multiple trials for a certain number of epochs, and during each trial it varies the possible values for a specific set of hyperparameters to identify the optimal values. The set of hyperparameters and the range of their associated values is defined prior to training and is referred to as the search space. Table \ref{tab:cnn_optuna_params} gives the hyperparameters optimised using Optuna, their description, and search space. The default sampler is the Tree-structured Parzen estimator (TPE) which divides trials into good and bad trials and uses the results of good trials to decide on the parameters to use on the next trial. We use Optuna for hyperparameter tuning as it is more efficient and flexible in comparison to traditional methods such as grid search or random search. In addition, the adaptive search strategy ensures that Optuna focuses on high-performing hyperparameter values when exploring different configurations in the search space. 


The CNN architecture was optimised by tuning hyperparameters related to model architecture (n\_conv\_blocks, n\_conv\_per\_block, n\_filters, scale\_filters, fc\_layers, fc\_size, kernel\_size, dilation\_rate), regularisation (wd, dropout, conv\_dropout), and the training process (lr, lr\_decay, decay\_steps, decay\_rate and batch\_size) where Table \ref{tab:cnn_optuna_params} gives a summary of their descriptions and search spaces. These control how deeply and broadly the network can extract and learn from spatial features and make predictions based on this. The number of convolutional blocks determines the depth of the network where increasing the depth enables the model to learn more complex patterns, where the initial blocks learn low-level features such as edges and later blocks learn more abstract features. The number of filters controls the base number of filters in the first convolutional block, and scaling filters double this number with each subsequent block. Although increasing these parameters generally improves the performance of the model, it can significantly increase the risk of overfitting, and after a certain period the improvement in performance becomes minimal. As a result, tuning these hyperparameters enables us to find the right balance between model performance and available resources. The hyperparameters for fully-connected layers sets the model complexity after convolution and these layers combine the extracted feature maps into the final predictions. Optimising the number and size of fully-connected or dense layers allows the model to adjust its capacity to the task at hand. If these are too large then the model may overfit, and if too small then the model may underfit. Larger kernels increase the receptive field so that the model can capture broader details. The increased dilation rate in the last convolutional layer in the final block also expands the receptive field, but it does so without increasing the total parameter count. The weight decay or L2 regularisation penalty is applied to the model weights such that it penalises large weights by adding a small term proportional to the squared norm of the loss weights, and as a result the optimiser is incentivised to keep the weights small. The dropout introduces noise in the fully-connected layers during training to reduce overfitting. The learning rate governs how quickly the model converges so the initial learning rate shapes the training behaviour by controlling whether or not this rate is constant or decays exponentially. We include both static and decaying schedules so the optimisation can find the best approach between constant or adaptive learning. If exponential decay is selected, then it is further tuned via the hyperparameters decay rate and decay steps which allows the learning rate to gradually reduce over time and encourages fine-tuning in later epochs. 

During the optimisation, Optuna seeks to maximise a given objective value, which in this case is the validation accuracy metric. If a trial shows lower accuracy than the median accuracy of prior trials, it is pruned early to decrease computational time. Figure \ref{fig:opt_history} shows the optimisation history showing the progression of the accuracy for $100$ trials, each with 30 epochs. In the top panel, the accuracy of each trial is given by the blue points, with pruned or failed trials plotted at the bottom of the figure. The red line indicates the best accuracy so far in the optimisation process. As seen in the figure, there is a steady improvement in model performance as the trials progress, which means that Optuna's sampling strategy works effectively in learning from prior trials to improve its hyperparameter selection for future trials. In the bottom panel, we isolate these results and show just the trials where the accuracy improved. We see that the largest improvements occur early on in the process and are followed by more fine-tuned improvements at later stages. 

In addition to finding the best hyperparameters to use for a given dataset, Optuna provides information on the relative importance of various hyperparameters during the optimisation process (Figure \ref{fig:hyperparameter_importance}) for this data split. We compute this using functional ANOVA (fANOVA; \citealp{fanova}) which quantifies the contribution of individual hyperparameters and the interactions between them by fitting a random forest regression model and decomposing the variance of the output to assess how each hyperparameter impacts it. In this work, we find that the dominant contributor to performance is `scale\_filters' (importance = 0.342). This implies that dynamically scaling the number of convolutional filters across the layers has a significant effect as this controls the capacity of the convolutional layers. The second and third most significant parameters are `wd' or weight decay (importance = 0.227) and `fc\_size' (importance = 0.108) respectively. The weight decay is important for regularisation and preventing overfitting, and the fully-connected layer size controls the capacity of the final classifier. Other hyperparameters which have moderate impact on the objective value are `dropout' and `n\_filters' which also play a part in determining the model's capacity and regularisation. These results are consistent with the established literature regarding CNNs where the model's performance is significantly influenced by hyperparameters controlling the network capacity and regularisation (\citealp{Srivastava2014}, \citealp{Simonyan2014}, \citealp{Zagoruyko2016}). The other hyperparameters have a negligible impact, which suggests that they do not have any significant contribution to our particular data and model configuration. However, we note that the hyperparameter importance values are based on a single data split and as such do not capture the variability that can occur across different training configurations. As a result, the fANOVA analysis can be considered as an exploratory analysis of the hyperparameters that most strongly influence the model performance for this specific training setup. These results can be used for further hyperparameter tuning if needed where the search spaces for high-impact hyperparameters can be expanded while low-impact hyperparameters can be reduced or removed. In addition, a more thorough assessment of hyperparameter importance can be conducted using multiple data splits, which is beyond the scope of this paper and will be left for future work.


\subsection{Model Architecture}
\label{model_architecture}

\begin{figure*}
    \centering
    \includegraphics[width=0.59\textwidth]{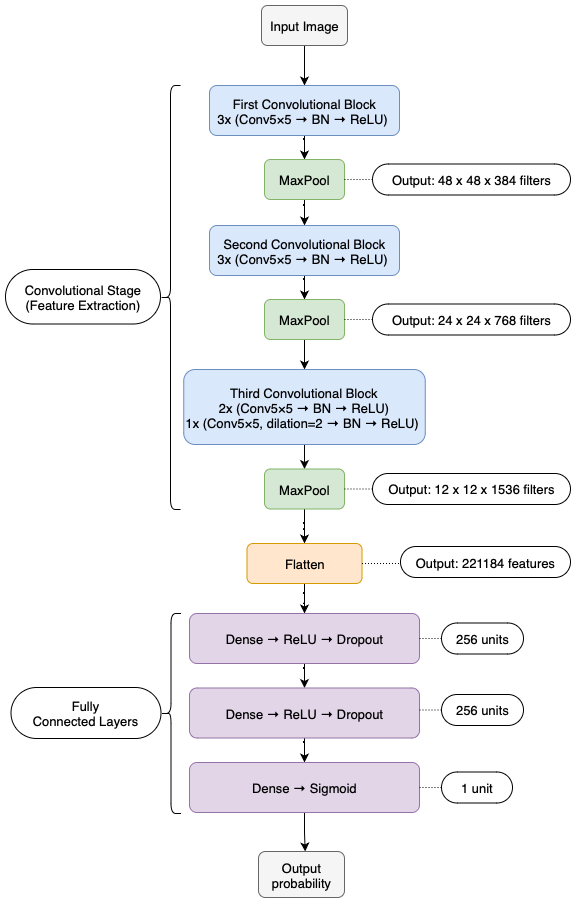}
    \caption[Convolutional Neural Network (CNN) architecture]{A representation of our Convolutional Neural Network architecture. The figure shows the overall structure of the CNN used to classify the double-lobed sources. The diagram shows the movement of the input 96$\times$96 input image through the series of convolutional blocks which extracts features, through a series of operations: convolutions, batch normalisation, ReLU activation and Max Pooling. The number of filters used are gradually increased in convolutional blocks and this increases the number of feature maps, while the max pooling reduces the image size. In the last convolutional block, we use a dilated convolution as it enables us to increase the receptive field and capture larger-scale information without adding more pooling or parameters. The feature maps are subsequently flattened and passed through the fully connected layers that perform the final classification. A more detailed description of the CNN architecture, including the different layer configurations, is given in Table \ref{tab:cnn_architecture} in Appendix \ref{appendix_cnn}.}
    \label{fig:cnn_flowchart}
\end{figure*}

This paper evaluates the effectiveness of using a CNN to perform a binary image classification of morphological tags such as the presence of the `double-lobed' tag. In this section, we describe the general CNN architecture based on the optimised hyperparameter and any modifications made (see Figure \ref{fig:cnn_flowchart} for the workflow and architecture). The best trial during the Optuna optimisation process achieves a validation accuracy of approximately $87\%$ using the hyperparameters given in Table \ref{tab:best_params}. Using these values, we define the architecture as given in the model summary (a complete breakdown of the architecture is given in Table \ref{tab:cnn_architecture} in Appendix \ref{appendix_cnn}) and compile it for training. 

\begin{table}
\centering
\caption{Best hyperparameter values for CNN from Optuna optimisation process}
\label{tab:best_params}
\begin{tabular}{ll}
\textbf{Hyperparameter} & \textbf{Value} \\
\hline
\textbf{n\_conv\_blocks}                    & 3 \\
\textbf{n\_conv\_per\_block}                & 3 \\
\textbf{n\_filters}                         & 384 \\
\textbf{scale\_filters}                     & True \\
\textbf{kernel\_size}                       & $5 \times 5$ \\
\textbf{dilation\_rate}                     & 2 \\
\textbf{fc\_layers}                         & 2 \\
\textbf{fc\_size}                           & 256 \\
\textbf{wd}                                 & 0.002 \\
\textbf{dropout}                            & 0.224 \\
\textbf{conv\_dropout}                      & False \\
\textbf{lr}                                 & $1.32 \times 10^{-5}$ \\
\textbf{lr\_decay}                          & exp \\
\textbf{decay\_steps}                       & 518 \\ 
\textbf{decay\_rate}                        & 0.897 \\
\textbf{batch\_size}                        & 16 \\
\hline
\label{tab:best_hyperparameters}
\end{tabular}
\end{table}

The CNN takes 96$\times$96 pixel greyscale cutouts of the radio sources as input and processes them through several stages of convolution, batch normalisation, activation, and pooling operations before reaching the fully-connected layers. The architecture starts with an input layer followed by 3 convolutional blocks, where each block consists of 3 convolutional layers and use Rectified Linear Units (ReLU; \citealp{ReLU}) activation and a kernel size of 5$\times$5. The number of filters in the blocks starts from a base of 384 in the first block and doubles in the following blocks, and this allows the network to progressively learn more abstract and high-level features. Each convolutional layer is regularised using L2 weight decay and is then followed by batch normalisation and this process helps to stabilise the learning. After each convolutional block, we apply max pooling to reduce the spatial dimensions so the model focuses on the most dominant features. 

We flatten the feature maps and follow this process with two fully-connected dense layers that contain 256 neurons each. We use the ReLU activation function and apply dropout to prevent overfitting. In the final layer, we use a single neuron with a sigmoid activation function to make a classification of whether or not the input source can be tagged as double-lobed. The sigmoid activation function is the ideal choice for a binary classification such as this. It outputs the model's predicted probability for the positive class (double-lobed) and we set the threshold (in this case the default 0.5) to classify sources as either positive or negative. We compile the model using the Adaptive Moment Estimation optimiser (Adam; \citealp{ADAM}) which is a commonly used stochastic optimiser which automatically adapts the size of the step each weight takes and this helps the model learn faster and stably. In addition, we use a learning rate scheduler based on exponential decay which slowly reduces the learning rate during training, and this enables the model to have large updates initially and more fine-grained updated as the epochs continue. 

In total, the model contains approximately 248,424,065 parameters, where 248,407,937 are trainable and only 16,128 are non-trainable as a result of batch normalisation. The high capacity and complexity of the architecture will enable it to learn complex features found in the radio images such that it can predict whether or not a source is double-lobed and potentially generalise well to unseen data. During the training process, the CNN uses binary cross-entropy as the loss function and binary accuracy as the main evaluation metrics. 


\begin{figure*}
    \centering
    \includegraphics[width=1\textwidth]{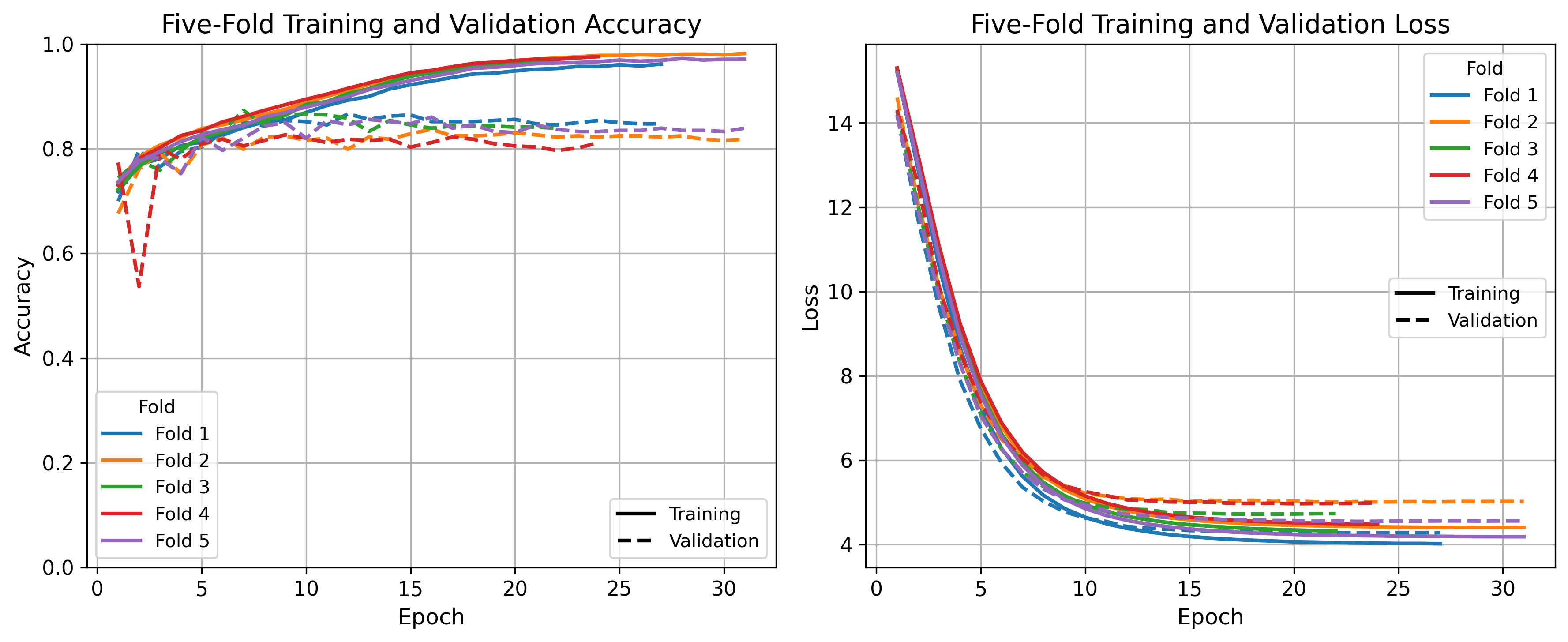}
    \caption[Cr]{The progression of the training and validation accuracy (left panel) and training and validation loss (right panel) as the CNN training progress across all five folds. In the left panel, we see that the accuracy steady rises for both the training and validation datasets in each fold, however validation accuracy plateaus faster and falls short of the training accuracy. In the right panel, we see that the loss for training and validation datasets both show a similar downward trend for all folds, but there is a small difference between them where the validation loss is slightly higher.}
    \label{fig:cv_training_metrics}
\end{figure*}

\subsection{Five-Fold Cross Validation}
\label{crossvalidation}

We perform five-fold stratified cross-validation to assess whether the performance of the CNN is dependent on the original training and validation split used during the optimisation process. We use the original set of 2,365 sources that were previously split into training and validation sources, while ensuring that the independent test set of 592 sources is not included. There are 817 non double-lobed and 1548 double-lobed sources in the set of 2,365 sources. As such, we divide them into five mutually exclusive folds using stratified splitting such that the class distribution is preserved across the separate folds. In each cross-validation run, we use four folds to train the CNN and use the remaining fold for validation. This corresponds to 1892 training sources and 473 validation sources, and each source was used for validation once. During each iteration of the cross-validation, the sources in the training folds are augmented using the same nine-factor augmentation procedure described in Section \ref{dataaugmentation} to increase the data variability, and this produces 17,028 images per training fold. We keep the 473 images in the validation fold unchanged. We train each fold for 50 epochs and use the validation performance for early stopping where the training is set to stop if the validation accuracy plateaus for 15 epochs and the model weights from the best-performing epoch are retained. The CNN architecture is described in Section \ref{model_architecture} with hyperparameter values selected by Optuna and are kept fixed during cross-validation. Therefore, cross-validation analysis performs additional runs of the experiment using five mutually exclusive splits, and this enables us to assess whether the performance of the CNN is stable and robust across different partitions of the data instead of relying on the results of a single training run.

In Figure \ref{fig:cv_training_metrics} we show the training and validation accuracy and loss curves for the five folds. In all folds, the training accuracy (given by the solid colour curves in the left panel) steadily increases and reaches accuracies of around 97\% to nearly $\sim99\%$ near the end. The validation accuracy (given by the dashed colour curves) follows a similar trajectory where it improves rapidly during the earlier epochs before it stabilises around $\sim82\%-86\%$, with some minor fluctuations and variation between folds. This is a slight decrease from the validation accuracy from the best trial during Optuna optimisation and could be attributed to stochastic variability in CNN training, including non-deterministic GPU operations. The loss curves across the five folds are shown on the right panel and they follow a similar pattern. The training loss (solid colour curves) decreases consistently as the training continues for each fold, decreasing from around 15 to about $\sim4-4.5$ by the final epoch. Although the validation loss curves (dashed colour curves) also show a consistent downward trend, they plateau relatively faster than the training curves at $\sim4.5-5$ for the folds. The separation between the training and validation curves indicates that there is a modest generalisation gap. This suggests that after an initial period where both the training and validation performance improves, there is a slight overfitting where the model keeps improving on training data, but this does not translate to a similar improvement in the validation data. However, the validation performance for each fold plateaus rather than diverge significantly from the training performance in the final epochs, which implies low-to-moderate overfitting. Despite this overfitting, the performance across each fold exhibits good generalisation on the validation set in general, and there is no indication of unstable performance. We note that the training terminates in different epochs in each fold due to the use of early stopping and this results in different lengths for the curves. The highest validation accuracy occurs at epochs 12, 16, 7, 9, and 16 for the five folds 1-5 respectively. As such, the best epoch range from 7 to 16, with the mean and median epoch being 12. Overall, the same behaviour is seen across the five folds. This suggests that the behaviour is not limited to the specific training and validation split used in the optimisation process, but is instead reasonably consistent across different splits of the available data.

We summarise the classification performance for the five cross-validation folds in Table \ref{tab:cross_validation_results}. There is some variation between the individual folds which is expected given that different sources are used for training and validation for each run. The accuracy ranges from approximately 0.827 to 0.873 across the five folds, while the AUC ranges from approximately 0.883 to 0.936, with a mean accuracy of $0.853\pm0.020$ and mean AUC of $0.907\pm0.021$. The uncertainties in these values represent the standard deviation across the five folds. The recall is consistently high across all five folds. The precision is similarly high for all folds, but shows slightly more variation between splits. The mean precision, recall, and F1-score for the double-lobed class were $0.876\pm0.023$, $0.904\pm0.017$, and $0.889\pm0.016$ respectively. In general, we see that despite small variations between the folds the overall performance is stable and consistent across the five runs. The standard deviations are also relatively small and the CNN produced similar results when trained on different mutually exclusive splits of the data. This shows that the model performance is not dependent on a single run using a particular training and validation split, and the CNN is generally able to classify double-lobed sources across different data splits. 

\begin{table}
\centering
\caption[]{Performance of the CNN with fixed hyperparameters selected via Optuna across the five stratified cross-validation folds. The precision, recall, and F1-score is for the double-lobed class prediction.}
\begin{tabular}{lccccc}
\textbf{Fold} & \textbf{Accuracy} & \textbf{AUC} & \textbf{Precision} & \textbf{Recall} & \textbf{F1-score} \\
\hline
Fold 1 & 0.867 & 0.936 & 0.880 & 0.923 & 0.901 \\
Fold 2 & 0.837 & 0.883 & 0.852 & 0.910 & 0.880 \\
Fold 3 & 0.873 & 0.914 & 0.911 & 0.894 & 0.902 \\
Fold 4 & 0.827 & 0.891 & 0.858 & 0.880 & 0.869 \\
Fold 5 & 0.861 & 0.913 & 0.879 & 0.913 & 0.895 \\
\hline
Mean & 0.853 & 0.907 & 0.876 & 0.904 & 0.889 \\
SD & 0.020 & 0.021 & 0.023 & 0.017 & 0.015 \\
\hline
\end{tabular}
\label{tab:cross_validation_results}
\end{table}

Since the cross-validation analysis shows that the CNN with hyperparameters chosen through the Optuna optimisation process have stable performance across the five mutually exclusive cross-validation splits, we conduct a final CNN training on all the available data that are not included in the independent test set. For the final model, we use all 2,365 sources for training instead of retaining a small subset of data for validation and early stopping based on validation. As such, we use the cross-validation analysis to decide on a fixed training duration. Since the best validation performance occurs between epochs 7 to 16, we train the final CNN for 20 epochs as this is a conservative training duration and provides us with a small margin to see if performance improves beyond epoch 16 without making the training unnecessarily long. We use the same data augmentation process for the training images, where each image is augmented with seven rotations at 45$\degree$ intervals and one horizontal flip. This increases the final training set from 2,365 sources to 21,285 sources. Subsequently, we initialise the final CNN which has the same architecture and hyperparameters as the models used during cross-validation (see Figure \ref{fig:cnn_flowchart}). We do not conduct any further optimisation or changes to the architecture. The final model is trained for the fixed 20 epochs after which we assess its performance using the sources in the test set. The test set contains 592 images which have been kept separate from the hyperparameter optimisation, five-fold cross-validation, and final training and as such have not been used prior to this. In the final stage, the CNN produces a sigmoid probability for each test source, where sources with probabilities greater than or equal to 0.5 are classified as double-lobed and those with probabilities less than 0.5 are classified as non double-lobed.

\section{Results and Discussion}
\label{results}

We train the final CNN model on the 21,285 sources for 20 epochs, and assess the performance using metrics such as accuracy, precision, recall, and F1-score for the independent test set. We also examine the area under the receiver operating characteristic curve (AUC) and use the Receiver Operating Characteristic (ROC) curve and the confusion matrix to evaluate the classification performance of the final model. Table \ref{tab:final_classification_results} shows that the final model with hyperparameter values listed in Table \ref{tab:best_hyperparameters} achieves an overall accuracy of 86\% for the test sample, with a weighted F1-score of 0.86. The double-lobe sources are identified with a high precision of 0.89 and a high recall of 0.90, resulting in a F1-score of around 0.90. This means that of all sources predicted as double-lobed about 89\% are correct, and the model correctly detects around 90\% of all actual double-lobed sources. Conversely, non double-lobed sources show a slightly lower precision of 0.80, lower recall of 0.79 and have an F1-score of 0.80, which means that a portion of the sources not double-lobed were misclassified as double-lobed. 

\begin{figure}
    \centering
    \includegraphics[width=1\columnwidth]{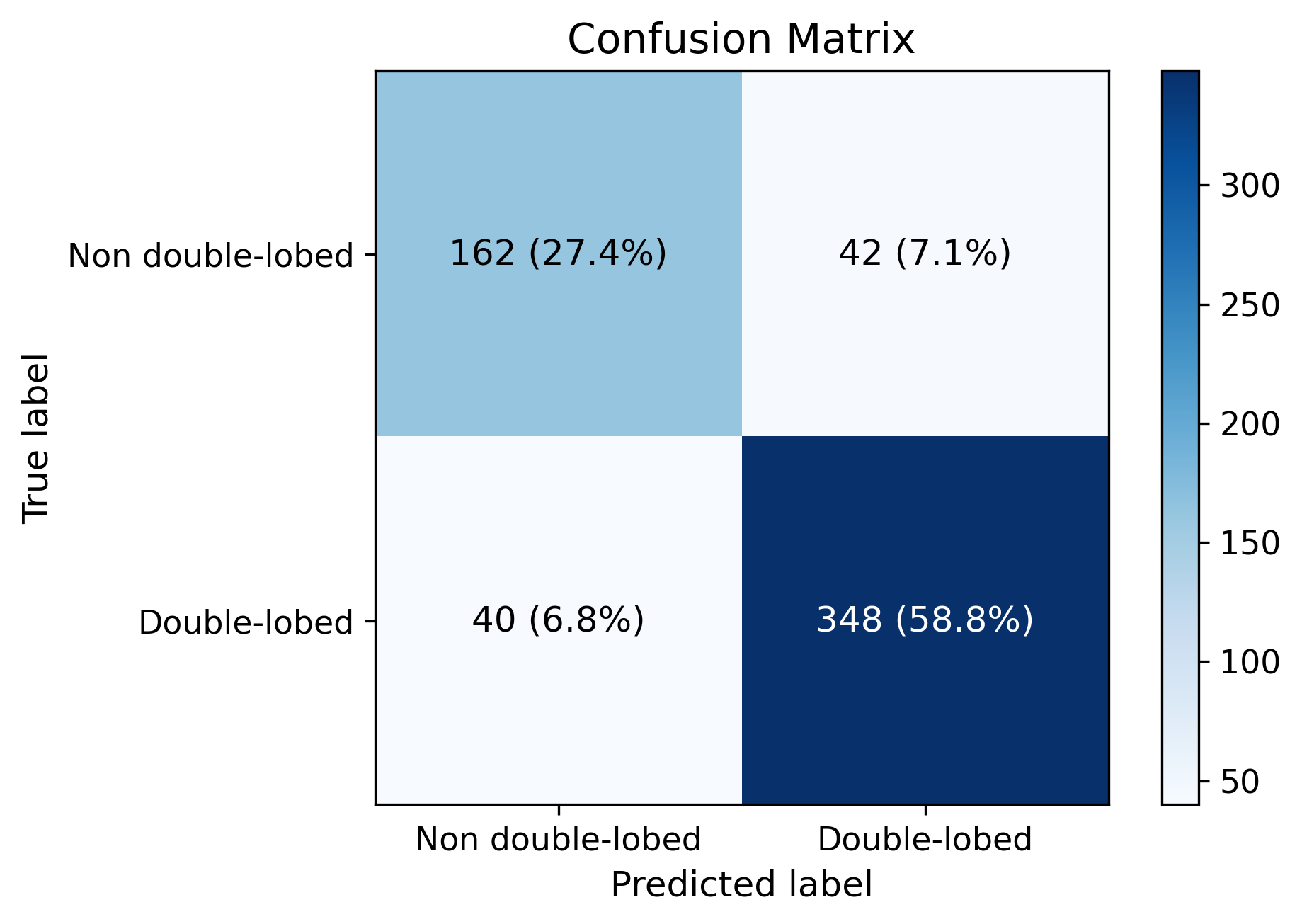}
    \caption[Confusion matrix with a summary of the model's predictions]{The confusion matrix gives a summary of the predictions made by the model. The model correctly classifies 162 non double-lobed sources and 348 double-lobed sources, and had 42 false positives and 40 false negatives. This indicates that the model has a high true positive rate and a reasonable false positive rate.}
    \label{fig:conf_matrix}
\end{figure}

The confusion matrix in Figure \ref{fig:conf_matrix} provides a visual breakdown of the predictions made by the model where it correctly predicts 162 out of 204 sources not double-lobed (true negatives) and 348 out of 388 double-lobed sources (true positives), 42 predictions where non double-lobed sources are misclassified as double-lobed (false positives), and 40 predictions where double-lobed sources were missed (false negatives). These results correspond to correct classifications of 89.7\% of the double-lobed sources and 79.4\% of the non double-lobed sources and indicate that the model is more likely to miss a few double-lobed sources than to incorrectly flag too many sources as double-lobed when they are not. In general, the model's weighted average precision, recall, and F1-score values show that there is strong performance and it is able to detect the majority of the true double-lobed sources correctly while maintaining a high precision.

\begin{table}
\centering
\caption[Classification report with precision, recall, F1-score and support values for the different classes]{Classification report from the final trained CNN (with hyperparameter values listed in Table \ref{tab:best_hyperparameters}) showing the precision, recall, F1-score and support values for the two classes in the test sample.}
\begin{tabular}{lcccc}
\textbf{Class} & \textbf{Precision} & \textbf{Recall} & \textbf{F1-score} & \textbf{Support} \\
\hline
Non double-lobed & 0.802 & 0.794 & 0.798 & 204 \\
Double-lobed & 0.892 & 0.897 & 0.895 & 388 \\
\hline
Accuracy &  &  & 0.862 & 592 \\
Macro avg & 0.847 & 0.846 & 0.846 & 592 \\
Weighted avg & 0.861 & 0.862 & 0.861 & 592 \\
\hline
\end{tabular}
\label{tab:final_classification_results}
\end{table}

\subsection{Receiver Operating Characteristic (ROC)}

\begin{figure}
    \centering
    \includegraphics[width=1\columnwidth]{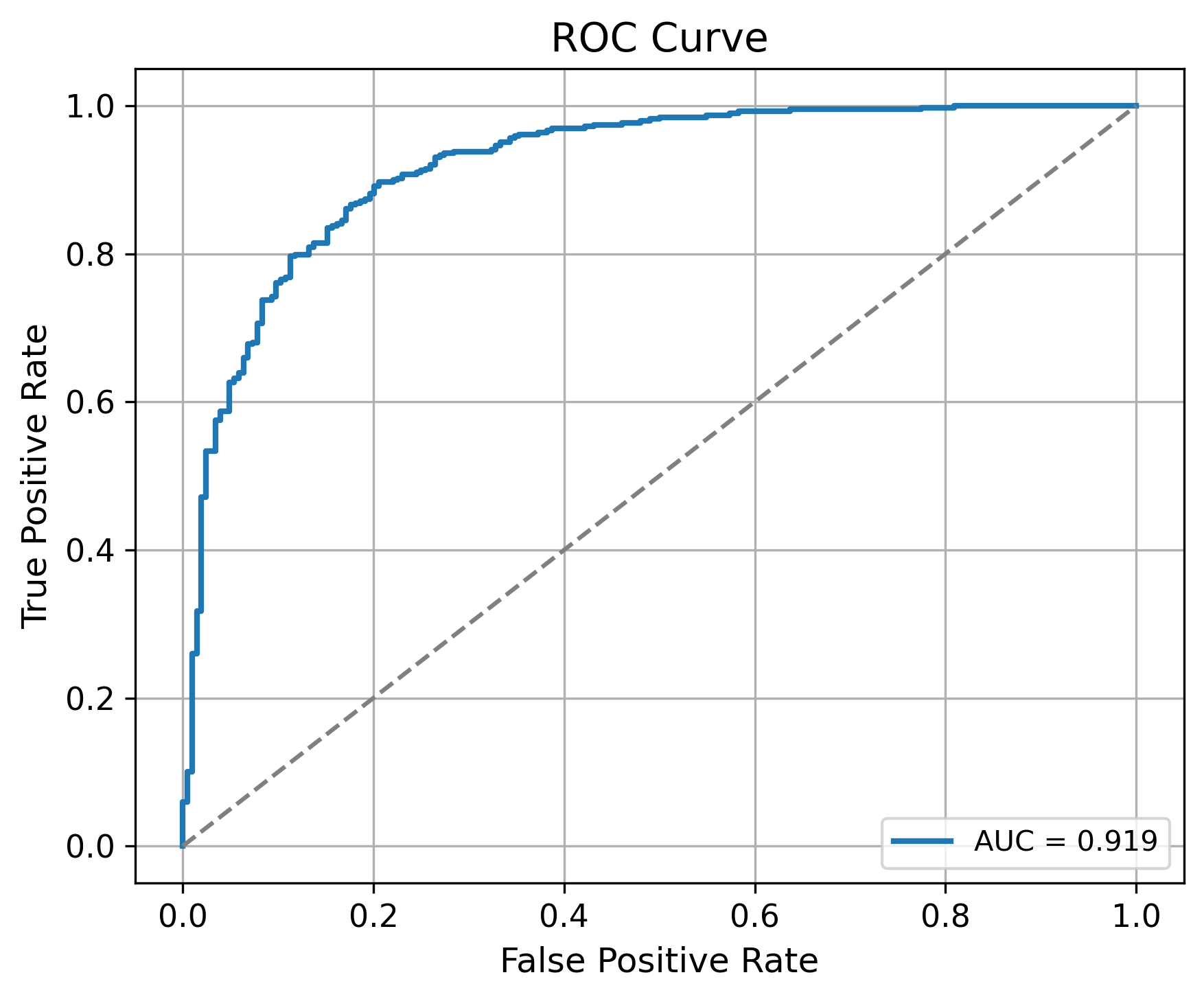}
    \caption[ROC curve for the CNN's predictions on whether or not a source is double-lobed]{The ROC curve which plots the true positive rate against the false positive rate with the diagonal line representing random predictions. The area under the curve (AUC) score is 0.919, and this high score indicates that the model is effective in distinguishing between double-lobed and non double-lobed source.}
    \label{fig:roc_curve}
\end{figure}

In addition to the four performance metrics, we evaluate the performance of the model using the Receiver Operating Characteristic (ROC) curve (Figure \ref{fig:roc_curve}). The ROC curve plots the rate of true positive against the rate of false positive at different classification thresholds. The diagonal line is the line of no-discrimination and would be the result of a random classifier where the true positive rate equals the false positive rate. As such, a ROC curve on the diagonal line indicates that the predictions are random. In our case, the ROC curve rises well above the line which shows that the predictions are better than random and the model is able to distinguish between the different classes. Moreover, the area under the curve (AUC) for the ROC curve quantifies how well the model can differentiate between classes where higher values indicate better performance. The AUC of 0.919 indicates a strong separability between double-lobed and non double-lobed sources, such that in approximately 92\% of random pairings of a double-lobed source and a non double-lobed one, the model will give a higher confidence to the double-lobed source. 

The final CNN performs well in multiple evaluation metrics, and the model's weighted average precision, recall, and F1-scores are approximately 0.86 for all metrics. The high accuracy and low loss achieved during training, combined with the high performance metrics of accuracy, precision, recall, and F1-score as well as the AUC of 0.919 of the test sample, show that the model is well suited for the classification task and is able to distinguish between the two classes across different decision thresholds. However, while the model achieves generally strong performance, there is still room for improvement for reducing the rate of false positives from the non double-lobed class. We note the dataset we use has a class imbalance with more double-lobed sources than non double-lobed sources in the training, validation, and testing samples. Such a class imbalance can bias the CNN towards the majority class and underrepresent the minority class such that the accuracy might not be fully reliable. Although our results with the other evaluation methods show that the model was able to differentiate effectively between the two classes and generalise to unseen data, it is still important to take this into consideration if applying the method to datasets with different or even more unequal class imbalances. In future work, we would introduce strategies to potentially mitigate this imbalance, for example using class weighting or focal loss. 


\subsection{Grad-CAMs}
\label{grad-cams}

\begin{figure*}
\centering
\begin{minipage}{1.0\textwidth}
\centering
	\begin{subfigure}{0.38\linewidth}
	\centering
	\includegraphics[width=0.77\linewidth]{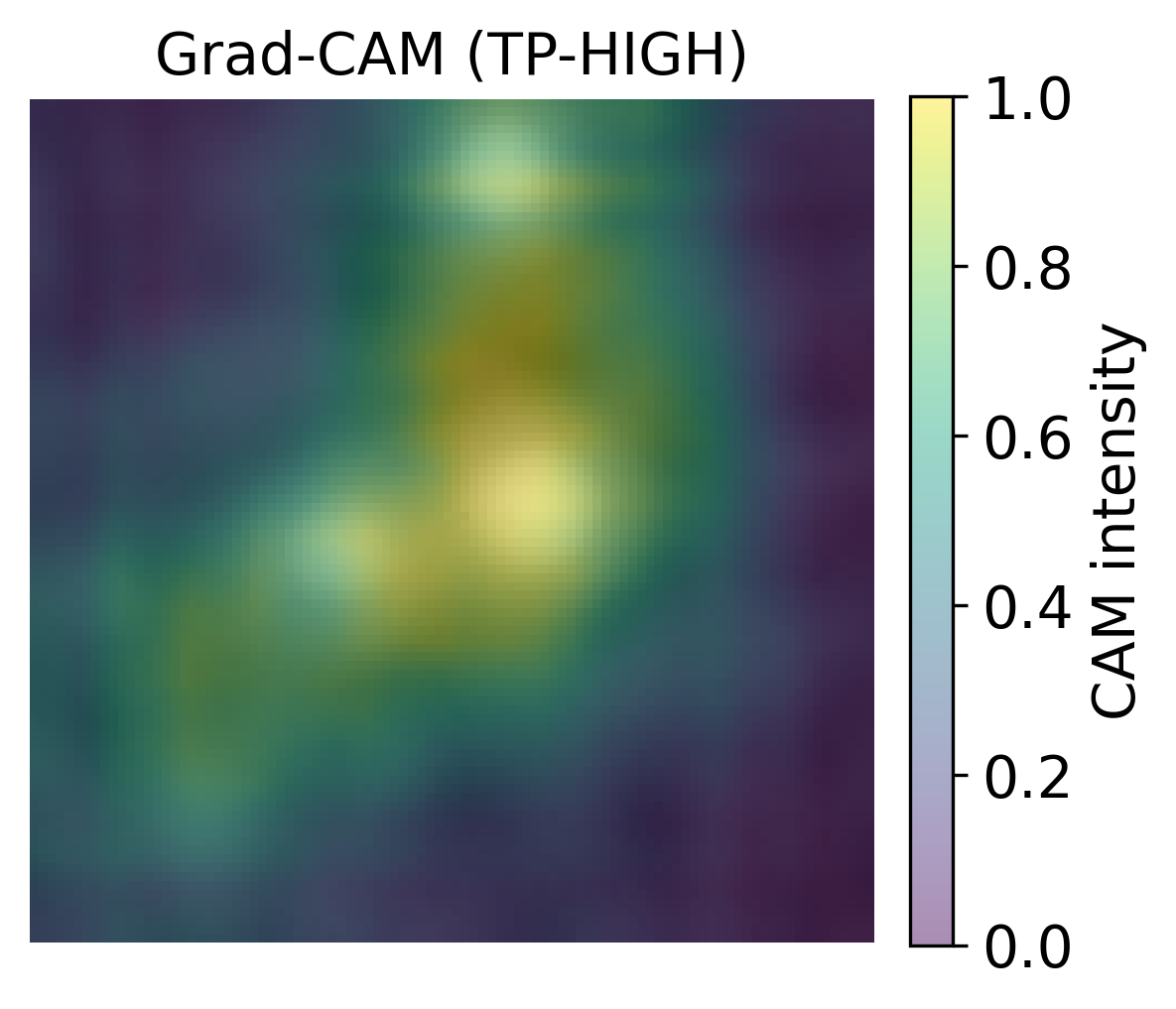}
	\caption{Predicted: Double-lobed (p=1.000, c=1.000); True: Double-lobed}
	\label{a}
	\end{subfigure}
    \hspace{0.04\linewidth}
	\begin{subfigure}{0.38\linewidth}
	\centering
	\includegraphics[width=0.77\linewidth]{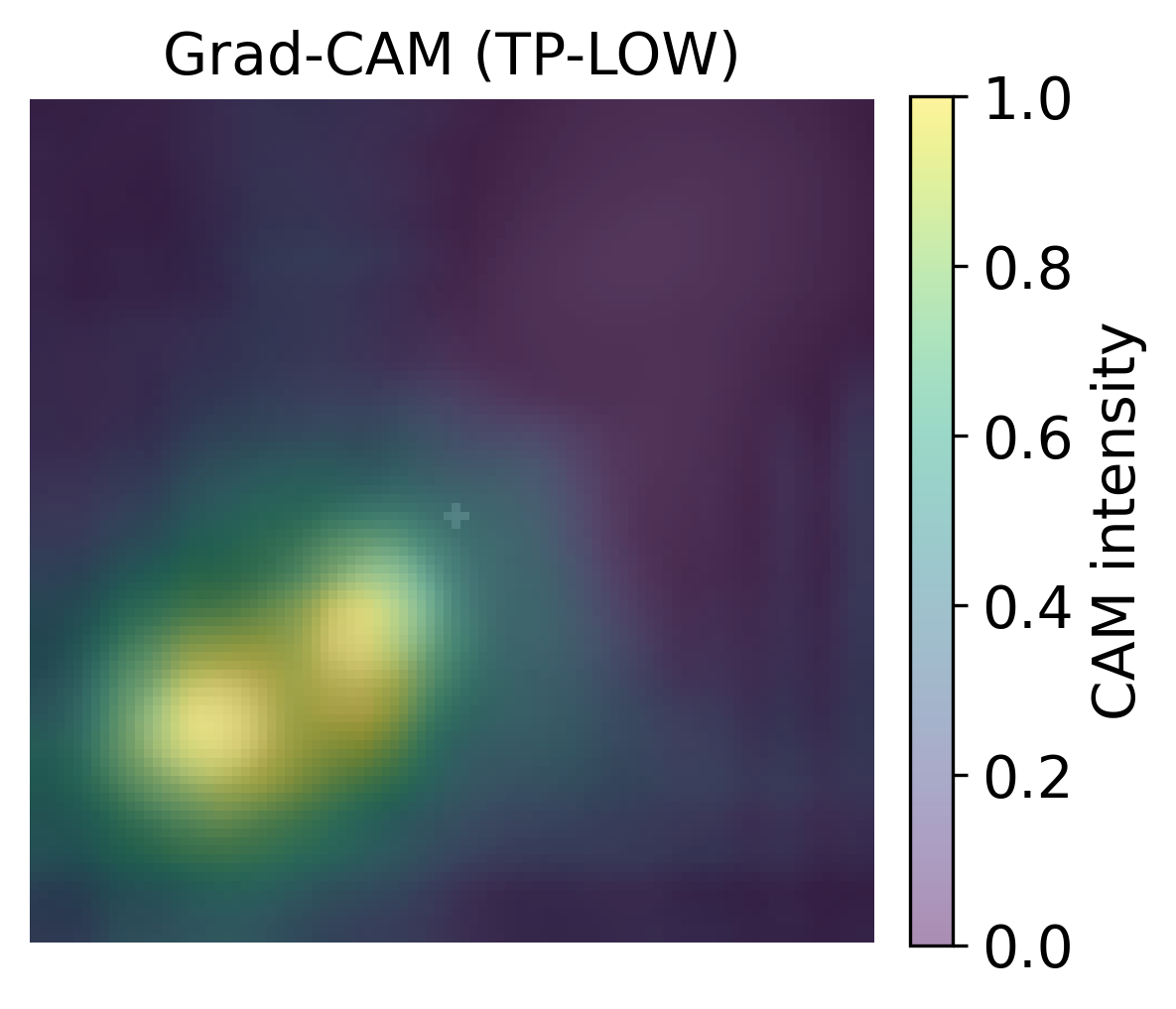}
	\caption{Predicted: Double-lobed (p=0.574, c=0.574); True: Double-lobed}
	\label{b}
	\end{subfigure}

\vspace{0.02\textwidth}

	\begin{subfigure}{0.38\linewidth}
	\centering
	\includegraphics[width=0.77\linewidth]{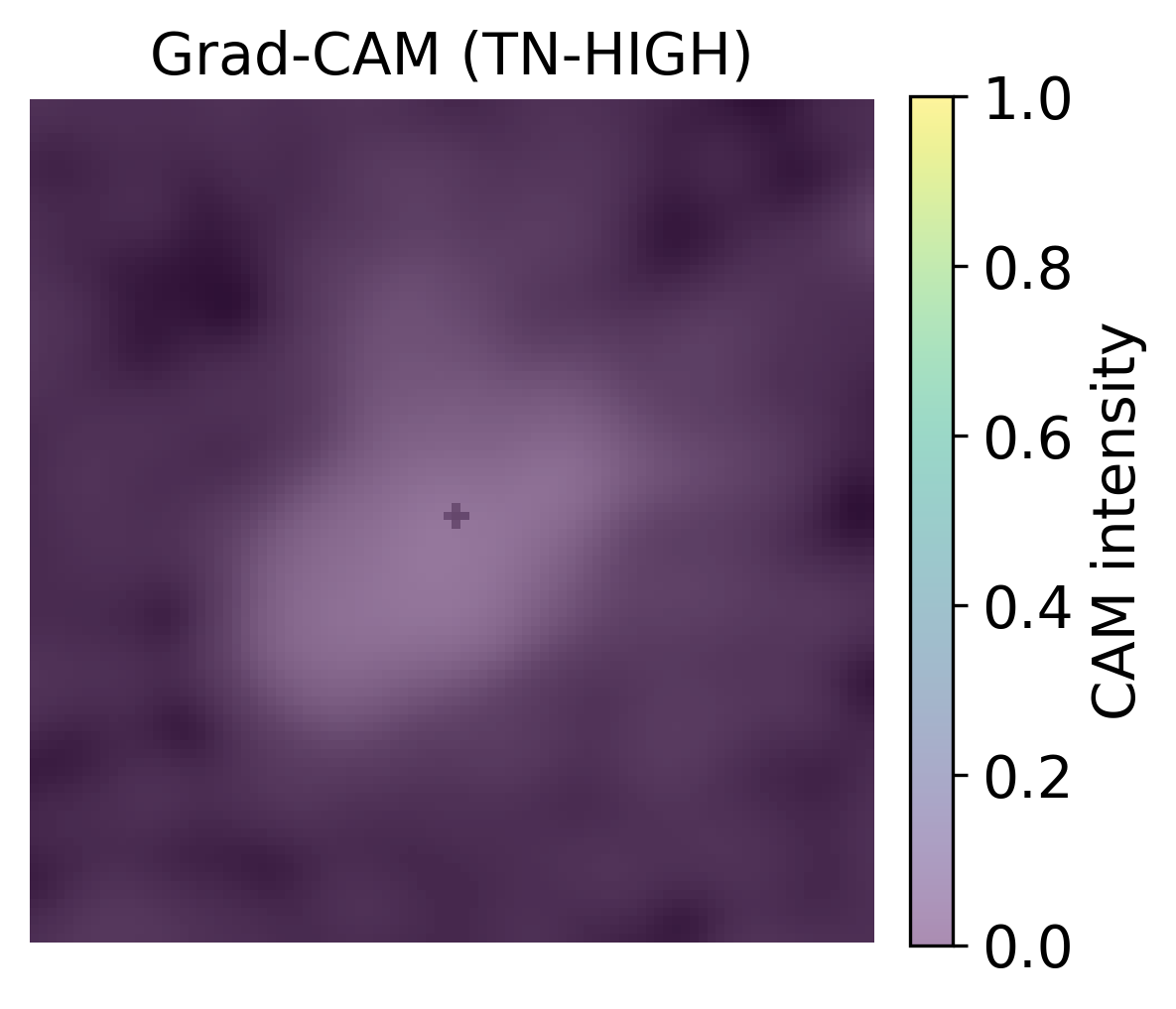}
	\caption{Predicted: Not double-lobed (p=0.000, c=1.000); True: Not double-lobed}
	\label{c}
	\end{subfigure}
    \hspace{0.04\linewidth}
	\begin{subfigure}{0.38\linewidth}
	\centering
	\includegraphics[width=0.77\linewidth]{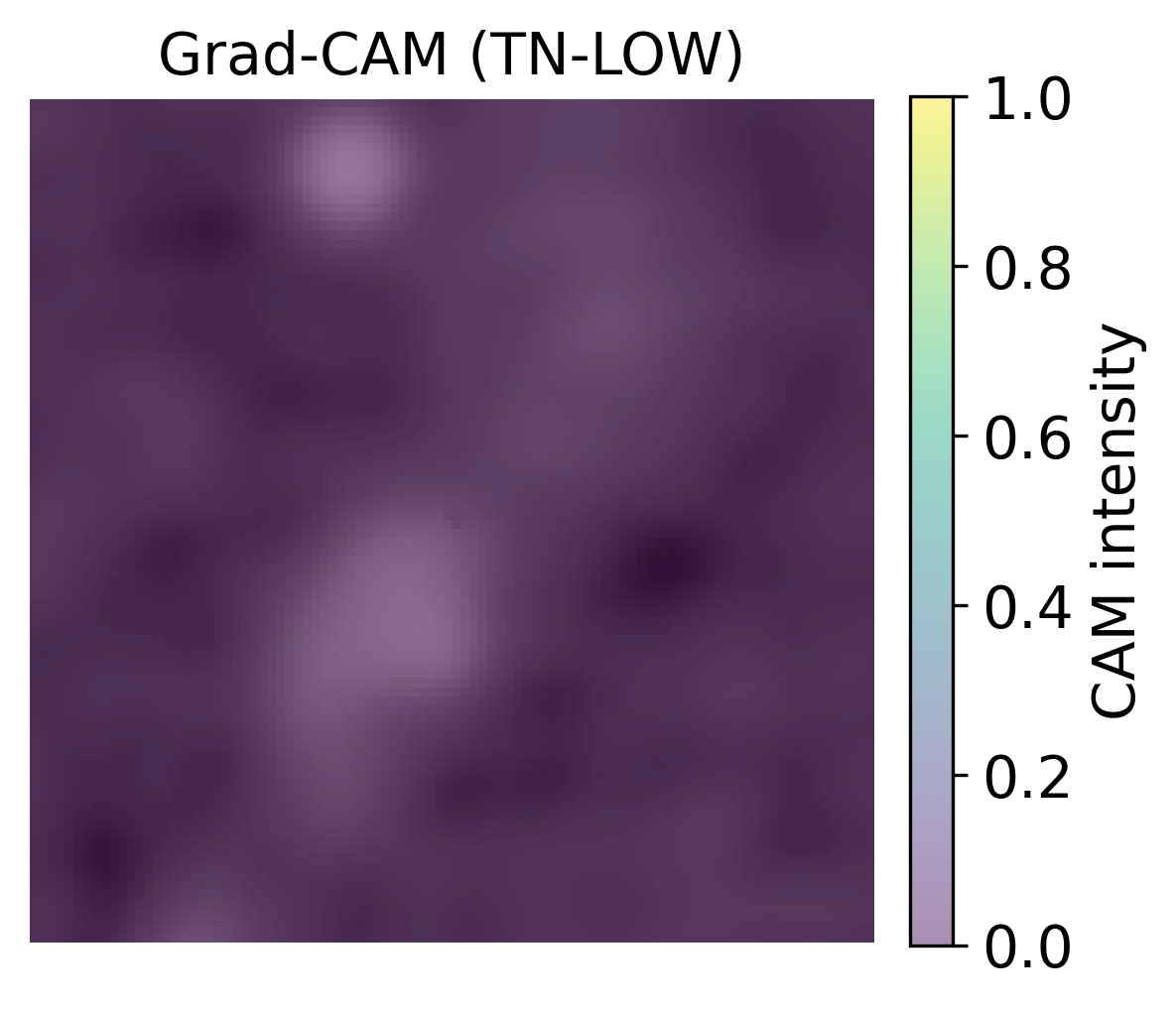}
	\caption{Predicted: Not double-lobed (p=0.470, c=0.530); True: Not double-lobed}
	\label{d}
	\end{subfigure}

\vspace{0.02\textwidth}

	\begin{subfigure}{0.38\linewidth}
	\centering
	\includegraphics[width=0.77\linewidth]{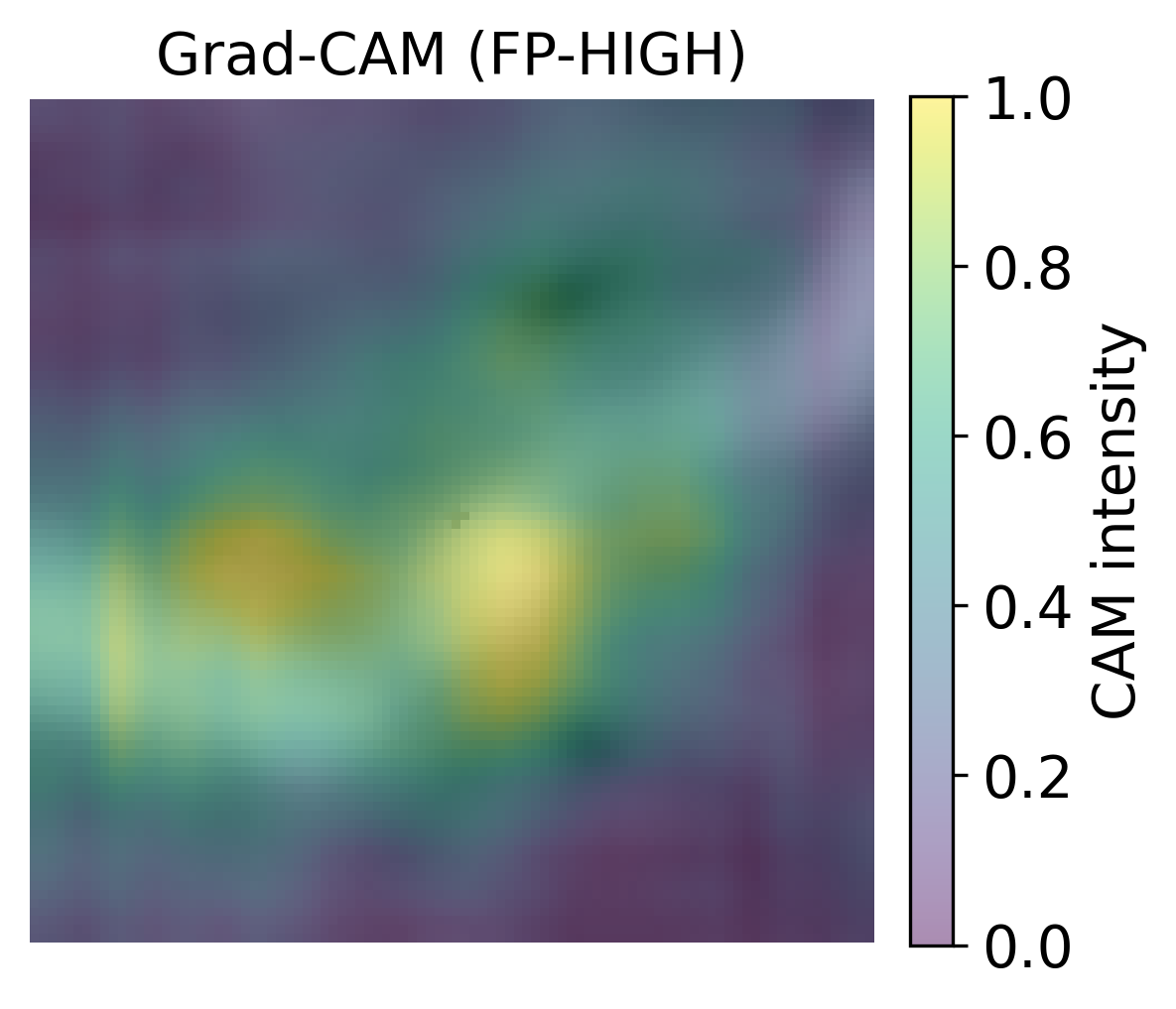}
	\caption{Predicted: Double-lobed (p=0.992, c=0.992); True: Not double-lobed}
	\label{e}
	\end{subfigure}
    \hspace{0.04\linewidth}
	\begin{subfigure}{0.38\linewidth}
	\centering
	\includegraphics[width=0.77\linewidth]{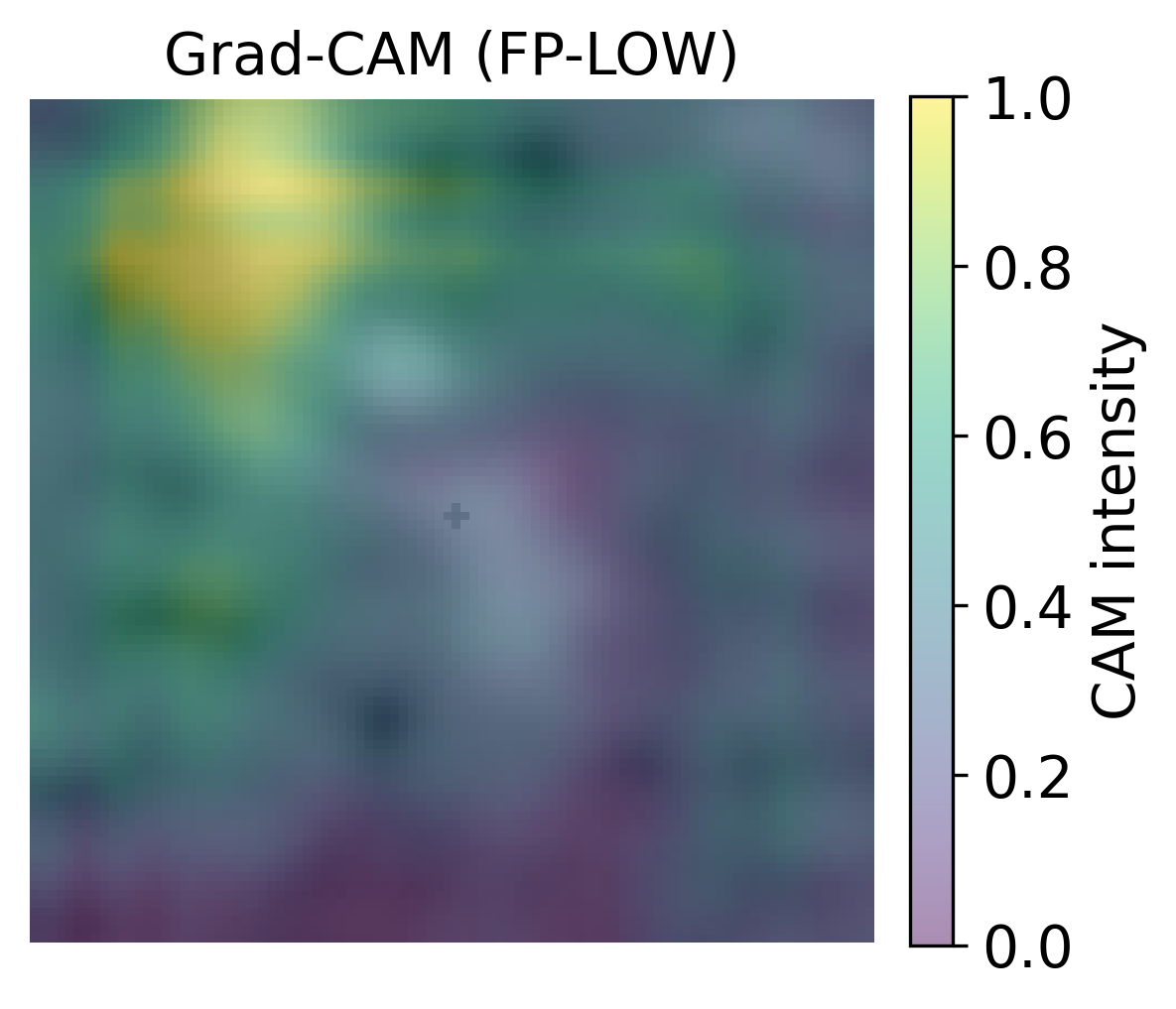}
	\caption{Predicted: Double-lobed (p=0.569, c=0.569); True: Not double-lobed}
	\label{f}
	\end{subfigure}

\vspace{0.02\textwidth}

	\begin{subfigure}{0.38\linewidth}
	\centering
	\includegraphics[width=0.77\linewidth]{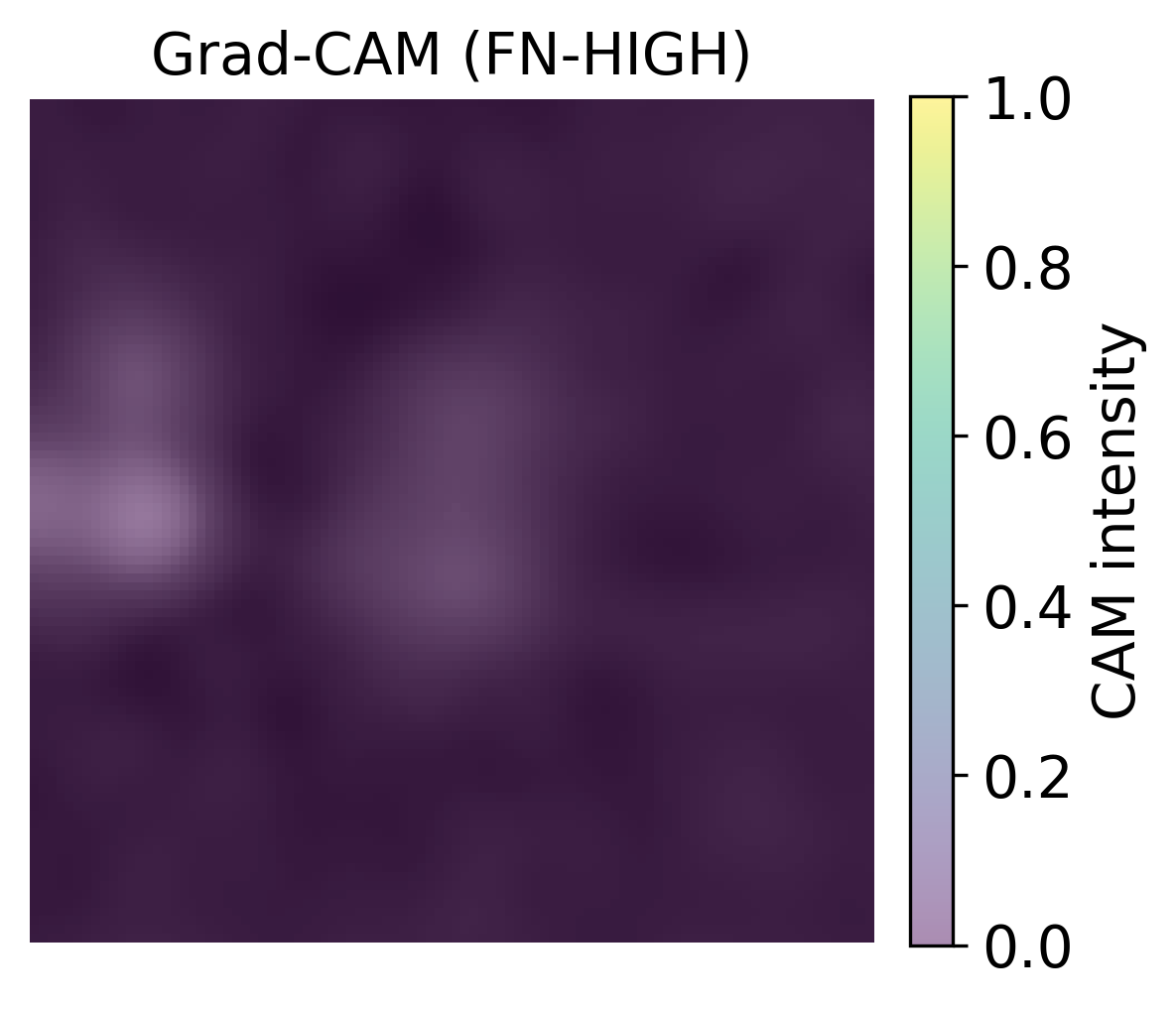}
	\caption{Predicted: Not double-lobed (p=0.011, c=0.989); True: Double-lobed}
	\label{g}
	\end{subfigure}
    \hspace{0.04\linewidth}
	\begin{subfigure}{0.38\linewidth}
	\centering
	\includegraphics[width=0.77\linewidth]{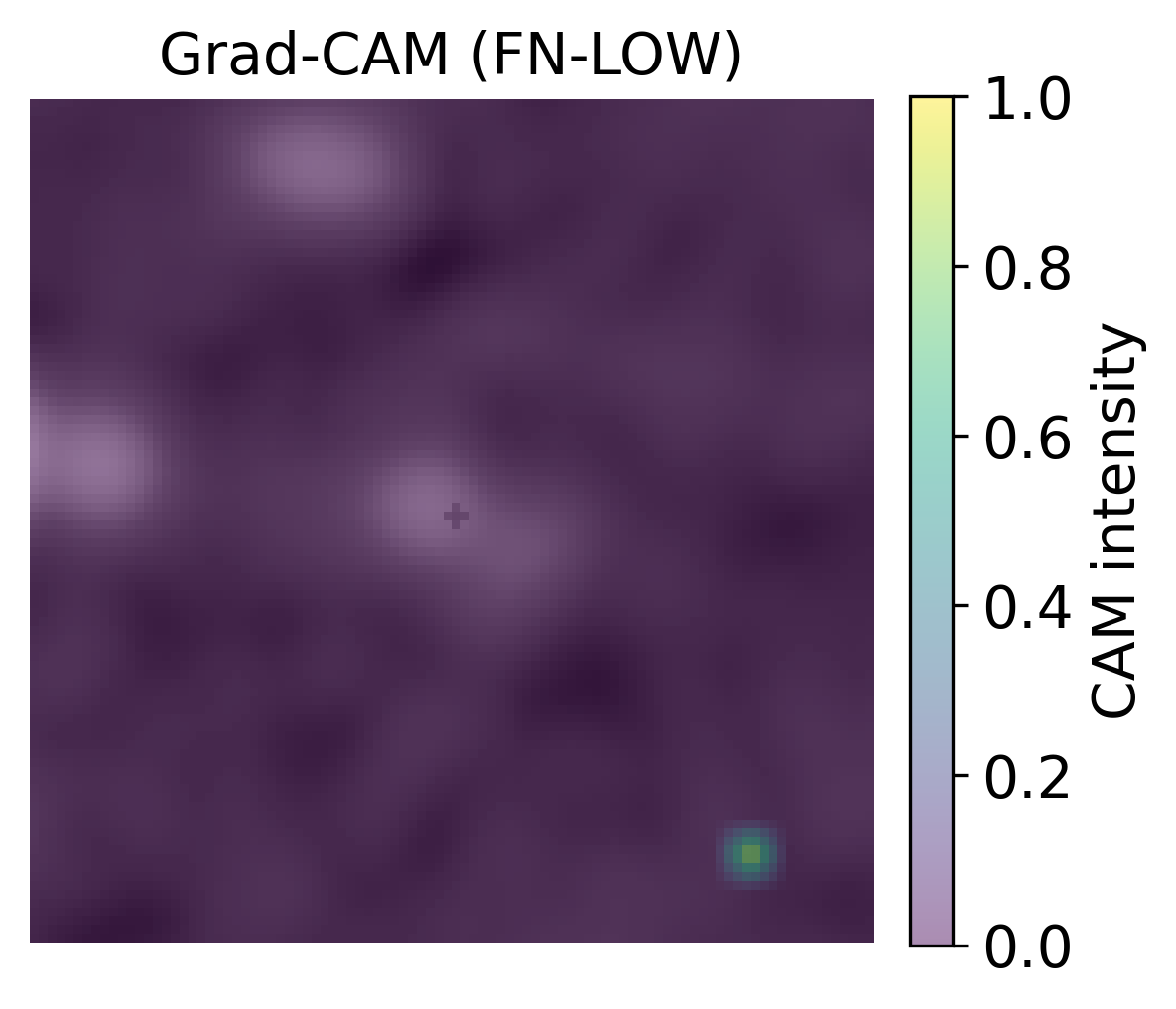}
	\caption{Predicted: Not double-lobed (p=0.464, c=0.536); True: Double-lobed}
	\label{h}
	\end{subfigure}

\end{minipage}
 \caption{Grad-CAM overlays showing which regions or features had the most impact on the class prediction. We show two randomly selected representative image from each class for TP, TN, FP, FN: one with a high-confidence score (in the 90th percentile) and one with low-confidence score (in the 10th percentile).}
 \label{fig:grad-cams}
\end{figure*}

We use Gradient-weighted Class Activation Mapping (Grad-CAM; \citealp{gradcams}) to visualise which regions of the radio source image has the most influence on the CNN's final prediction. Grad-CAMs do so by computing the gradient of the prediction of a given class with respect to the values of the feature maps in the last convolutional layer. These gradients are then averaged to create a heatmap which is overlaid over the original image, where the warmer colours show which parts of the input image influenced the model's final prediction. Grad-CAMs are specific to each class so it shows the features that resulted in that particular class prediction which makes it a useful tool to confirm how the CNN distinguishes between double-lobed sources and non double-lobed sources. We produce Grad-CAMs to explore True Positives (TP), True Negative (TN), False Positives (FP), and False Negatives (FN) predictions. We choose two random representative images from each class (Figure \ref{fig:grad-cams}) where one has a high-confidence score (from the 90th percentile of prediction confidence) and the other has a lower-confidence score (from the 10th percentile), and these images give insight into the model's decision-making process during classification.

\begin{itemize}
\item In panel 3.10a: TP with high-confidence and the Grad-CAM heatmap classifies a double-lobe with high probability. The heatmap shows that the activation focuses on the extended structure with strong activation around the two distinct radio lobes on opposite sides. This indicates the model is able to recognise one of the characteristic features of a double-lobed radio galaxy.
\item In panel 3.10b: TP with relatively low-confidence where the heatmap shows more uncertainty in its prediction. The model primarily focuses on the two bright regions that could potentially form a pair of lobes however the activation is somewhat localised leading to a less certain classification compared to the first example. 
\item In panel 3.10c: TN where the CNN correctly predicted a non double-lobed source with high-confidence. The activation is relatively diffuse and model did not find any features or regions consistent with a double-lobe.
\item In panel 3.10d: TN with a low confidence score where the model detected a feature that it could potentially categorise as a lobe. Although this was then deemed insufficient for a double-lobed prediction, it still lowered its confidence in the negative prediction.
\item In panel 3.10e: FP with high confidence where the heatmap shows several distinct bright regions in the image which the model may have mistook as radio lobes leading to a misclassification. This potentially reveals a drawback where the model may have learned to associate any two bright sources of emission as double-lobed making it more vulnerable to false positives. However, our false positive rate is low at 6.8$\%$ of the test set so these cases are relatively infrequent.  
\item In panel 3.10f: FP with low confidence where the model focuses on several regions, including two regions that it considers to be in a lobe-like pattern, but the activations are somewhat scattered which leads to a lower confidence in the misclassification. 
\item In panel 3.10g: FN where the Grad-CAM misses a double-lobed source and classifies it as negative with a high-confidence score. The activation is mainly diffuse and it does not highlight the two lobes in the source. This could be the result of the two lobes being faint and low-contrast leading to the model focusing on a random feature in the background.
\item In panel 3.10h: FN with a low-confidence where the Grad-CAM's attention is scattered leading to ambiguity such that it missed a double-lobed source. However, the classification of non double-lobed has a low confidence. 
\end{itemize}

Therefore, the Grad-CAM visualisations show that accurate predictions that were made with high-confidence align with physically meaningful features in the input radio images, where the presence of key features such as two lobes lead to a correct prediction, and incorrect predictions generally arise as a result of incomplete section of features or confusion with features that might look like a radio lobe or faint lobes. This analysis highlights the model's strength in being able to detect the typical; double-lobes morphology, and whereas faint, asymmetric or artefacts in the image tends to create confusion.

\subsection{Implications for Classification}
\label{implications}

This work demonstrates that the trained CNN with architecture based on optimisation is able to learn meaningful morphological features for identifying double-lobed radio sources. This aligns with the broader literature which has shown that CNNs are widely used for radio galaxy morphology classification because of their ability to extract and learn relevant features directly from radio image data. Previous work with CNNs focused on traditional morphological labels, for example distinguishing between the FR classes or between compact and extended sources, and achieved high accuracy. In contrast to this, our work focuses on a tag-based approach and the results show that CNNs can also be effectively applied to tags related to specific morphological features. In general, this work will be able to support the identification and classification of complex radio sources in large-scale radio surveys. The catalogues obtained from these surveys are expected to contain millions of sources (\citealp{Norris2017}) and as such will pose a `big data’ challenge. As a result, manual classification based on rigid criteria as associated with traditional labels becomes impractical. As such, one of the primary advantages of annotating specific morphological features is its flexibility and scalability and this may be better suited to the diverse and complex structures that can be observed in these surveys.

\section{Conclusions}
\label{conclusions}

In this paper, we present a framework for identifying double-lobed radio sources in surveys, combining manual tagging of specific features, automated hyperparameter optimisation and supervised machine learning algorithms such as a Convolutional Neural Network (CNN). In the first stage, we manually tag the radio sources in the Zooniverse platform by choosing from a list of predetermined tags: core, jet, tail or plume, bent or curved, double-lobed, edge-brightened, centre-brightened, diffuse or amorphous emission, asymmetric, multiple structures, and uncertain, instead of more formal morphological classes such as FR I, FR II, or X-shaped, etc. as proposed by \citet{Rudnick2021}. We make judgments on which tags apply based on a criteria based on the presence or absence of features. In the second stage, we conduct hyperparameter optimisation using Optuna where the objective is to maximise the validation accuracy. This process explored a wide search space for various hyperparameters, controlling factors such as depth, kernel size, dropout rates, learning rate schedules, etc., and systematically identified the strongest hyperparameter combinations by conducting 100 trials with 30 epochs for each. The best trial during the optimisation process achieves a validation accuracy of $\sim$ 87\%. We generate diagnostic plots, including optimisation history and hyperparameter importance rankings plots and these provide valuable insight into the relationships between the hyperparameters themselves as well as their impact on the objective.

In the third stage, we use five-fold stratified cross-validation to get a more robust estimate of the model's generalisation ability by repeating the experiment across several mutually exclusive splits of the dataset. We use the fine-tuned hyperparameters from optimisation to build the CNN models. The optimisation ensured that the model would be able to differentiate between the double-lobed and non double-lobed sources and mitigate possible risks of underfitting or overfitting, and this process ensures that the results are not relying on a single training and validation split. The model generally shows stable performance where the learning curves show similar behaviour across the five runs. It achieves strong performance in the accuracy and loss metrics, with training accuracies reaching approximately 99$\%$, validation accuracy of $\sim82\%-86\%$, training loss of $\sim4-4.5$, and validation loss of $\sim4.5-5$. While the validation metrics are strong, the results highlight that there is low-to-moderate overfitting where the model learns the training data very well but is not able to capture all the variability in the validation data. This shows that there is room for improvement in reducing overfitting, for example introducing stronger regularisation, increased data augmentation, or a lower patience for the early stopping function during training. The cross-validation gives a mean accuracy of $0.853\pm0.020$, AUC of $0.907\pm0.021$, precision of $0.876\pm0.023$, recall of $0.904\pm0.017$, and F1-score of $0.889\pm0.015$. The variations between the folds are relatively small and demonstrates that the results are not driven by the specific data split used in the optimisation process.

In the next stage, we train the final CNN model on the full dataset of available sources which are not included in the independent test set, and this produces 21,285 images after augmentation. Since we do not retain any validation subset that can be used for early stopping, we use the cross-validation analysis to choose a training duration of 20 epochs. We assess the performance of this final trained CNN using the test set. The unseen test sample achieves an accuracy of 86$\%$ and the ROC curve had an AUC of 0.919 which indicates strong discrimination between double-lobed and non double-lobed sources. For the double-lobed class, the precision, recall, and F1-score are 0.892, 0.897, and 0.895 respectively. These values are close to the mean results from the cross-validation analysis which show that the performance across the five mutually exclusive validation splits is consistent with that of the final independent test performance. In general, the cross-validation analysis show that the CNN performance is not reliant on a single run and is robust to changes in the data splits. We conduct Grad-CAM visualisations to inspect which morphological features or regions in the input images lead to the predictions made by the model. The results show that the model is able to detect the relevant morphological features associated with a double-lobed, however it tends to make misclassifications when there is asymmetry or artifacts in the images. In general, our work presents a scalable and efficient method for classifying complex radio morphologies in large-scale radio surveys and can be refined further in future work.

Future work could include conducting a second round of optimisation where we select the key features using the analytics to fine-tune them further. We can adapt this method for multi-label morphological classification, where the CNN is trained on the multiple labels from our tagging scheme simultaneously. In addition, we note that the cross-validation is applied to the CNN with fixed hyperparameters based on Optuna optimisation, rather than the hyperparameter optimisation being repeated within each fold. In future work we could explore nested optimisation within the cross-validation analysis. We can also further fine-tune our methodology and explore transferring our methodology to other radio morphology classification tasks and survey datasets. Furthermore, we can consider more sophisticated machine learning approaches such as Vision Transformer (ViT; \citealp{Dosovitskiy2020}) or foundation models. ViT models apply transformer architecture (\citealp{Vaswani2017}) to computer vision and splits an image to equal sized patches and processes them with a mechanism called self-attention which enables the model to gain a global understanding of the relationship between all the features simultaneously. \citet{Lin2021} used a ViT model to classify the morphologies of $\sim150,000$ training images from Galaxy Zoo and achieved results on par with a ResNet-50 CNN. Foundation models are large-scale deep learning models which have been pre-trained on large amounts of diverse data and can be fine-tuned and adapted for a wide range of different tasks including astronomical tasks such as classification, regression, or segmentation (\citealp{Bommasani2021}). An example of a cross-modal foundation model used in astronomy is AstroCLIP (\citealp{Parker2024}) which can embed galaxy images and spectra into a shared latent space and can used for a variety of tasks, including photometric redshift estimation, galaxy property estimation, and morphology classification. For a photometric redshift estimation task, AstroCLIP was able to achieve results on a similar level to results from a ResNet18 CNN which had been specifically trained for the task. As such, future work can include exploring whether such state-of-the-art machine learning approaches such as ViT and foundation models could be meaningful alternatives to a CNN for a tag-based morphological classification task.



\section*{Acknowledgements}

This publication uses data generated via the Zooniverse.org platform, development of which is funded by generous support, including a Global Impact Award from Google, and by a grant from the Alfred P. Sloan Foundation. This work made use of Astropy:\footnote{http://www.astropy.org} a community-developed core Python package and an ecosystem of tools and resources for astronomy \citep{astropy:2013, astropy:2018, astropy:2022}. Other packages used in this paper were Matplotlib (\citealp{Matplotlib}), NumPy (\citealp{Numpy}), TensorFlow (\citealp{tensorflow2015}, and scikit-learn (\citealp{scikit_learn}).

This scientific work uses data obtained from Inyarrimanha Ilgari Bundara / the Murchison Radio-astronomy Observatory. We acknowledge the Wajarri Yamaji People as the Traditional Owners and native title holders of the Observatory site. CSIRO's ASKAP radio telescope is part of the Australia Telescope National Facility (https://ror.org/05qajvd42). Operation of ASKAP is funded by the Australian Government with support from the National Collaborative Research Infrastructure Strategy. ASKAP uses the resources of the Pawsey Supercomputing Research Centre. Establishment of ASKAP, Inyarrimanha Ilgari Bundara, the CSIRO Murchison Radio-astronomy Observatory and the Pawsey Supercomputing Research Centre are initiatives of the Australian Government, with support from the Government of Western Australia and the Science and Industry Endowment Fund. This paper includes archived data obtained through the CSIRO ASKAP Science Data Archive, CASDA (https://data.csiro.au).

\section*{Conflict of Interest}

Authors declare no conflict of interest.

\section*{Data Availability}
 
The data underlying this article are available from the corresponding author upon reasonable request.



\bibliographystyle{mnras}
\bibliography{example} 


\appendix
\label{appendix}




\section{Detailed CNN Architecture}
\label{appendix_cnn}

Table \ref{tab:cnn_architecture} summarises the CNN architecture used in our work. The model consists of three convolution blocks with 5x5 kernels, batch normalisation, and ReLU activation, followed by max pooling for spatial downsampling. We progressively increase the feature depth from 384 to 1536 filters. After the convolutional stage, we flatten the feature maps and pass them through two fully connected layers with 256 units each followed by dropout. In the final dense layer, we apply sigmoid activation which outputs the probability of the double-lobed class.
\begin{table*}
\centering
\caption{Detailed CNN architecture showing the configuration, output dimensions and parameter count of each layer.}
\begin{tabular}{lclcccccc}
\hline
\textbf{Layer name} & \textbf{Function} & \textbf{Output shape} & \textbf{Depth} & \textbf{Kernel size} & \textbf{Strides} & \textbf{Padding} & \textbf{Dilation} & \textbf{Parameters} \\
\hline
input\_1               & InputLayer         & (None, 96, 96, 1)   & (None, 96, 96, 1)  &  --   & --   & --    & --    & 0 \\
conv2d                 & Conv2D             & (None, 96, 96, 384)   & 384 filters        & 5×5   & 1×1   & same  & 1×1   & 9,600 \\
batch\_normalisation   & BatchNormalization & (None, 96, 96, 384)   & 384                & --    & --    & --    & --    & 1,536 \\
activation             & Activation         & (None, 96, 96, 384)   & 384                & --    & --    & --    & --    & 0 \\
conv2d\_1              & Conv2D             & (None, 96, 96, 384)   & 384 filters        & 5×5   & 1×1   & same  & 1×1   & 3,686,400 \\
batch\_normalisation\_1& BatchNormalization & (None, 96, 96, 384)   & 384                & --    & --    & --    & --    & 1,536 \\
activation\_1          & Activation         & (None, 96, 96, 384)   & 384                & --    & --    & --    & --    & 0 \\
conv2d\_2              & Conv2D             & (None, 96, 96, 384)   & 384 filters        & 5×5   & 1×1   & same  & 1×1   & 3,686,400 \\
batch\_normalisation\_2& BatchNormalization & (None, 96, 96, 384)   & 384                & --    & --    & --    & --    & 1,536 \\
activation\_2          & Activation         & (None, 96, 96, 384)   & 384                & --    & --    & --    & --    & 0 \\
max\_pooling2d         & MaxPooling2D       & (None, 48, 48, 384)   & 384                & 2×2   & 2×2   & valid & --    & 0 \\
conv2d\_3              & Conv2D             & (None, 48, 48, 768)   & 768 filters        & 5×5   & 1×1   & same  & 1×1   & 7,372,800 \\
batch\_normalisation\_3& BatchNormalization & (None, 48, 48, 768)   & 768                & --    & --    & --    & --    & 3,072 \\
activation\_3          & Activation         & (None, 48, 48, 768)   & 768                & --    & --    & --    & --    & 0 \\
conv2d\_4              & Conv2D             & (None, 48, 48, 768)   & 768 filters        & 5×5   & 1×1   & same  & 1×1   & 14,745,600 \\
batch\_normalisation\_4& BatchNormalization & (None, 48, 48, 768)   & 768                & --    & --    & --    & --    & 3,072 \\
activation\_4          & Activation         & (None, 48, 48, 768)   & 768                & --    & --    & --    & --    & 0 \\
conv2d\_5              & Conv2D             & (None, 48, 48, 768)   & 768 filters        & 5×5   & 1×1   & same  & 1×1   & 14,745,600 \\
batch\_normalisation\_5& BatchNormalization & (None, 48, 48, 768)   & 768                & --    & --    & --    & --    & 3,072 \\
activation\_5          & Activation         & (None, 48, 48, 768)   & 768                & --    & --    & --    & --    & 0 \\
max\_pooling2d\_1      & MaxPooling2D       & (None, 24, 24, 768)   & 768                & 2×2   & 2×2   & valid & --    & 0 \\
conv2d\_6              & Conv2D             & (None, 24, 24, 1536)  & 1536 filters       & 5×5   & 1×1   & same  & 1×1   & 29,491,200 \\
batch\_normalisation\_6& BatchNormalization & (None, 24, 24, 1536)  & 1536               & --    & --    & --    & --    & 6,144 \\
activation\_6          & Activation         & (None, 24, 24, 1536)  & 1536               & --    & --    & --    & --    & 0 \\
conv2d\_7              & Conv2D             & (None, 24, 24, 1536)  & 1536 filters       & 5×5   & 1×1   & same  & 1×1   & 58,982,400 \\
batch\_normalisation\_7& BatchNormalization & (None, 24, 24, 1536)  & 1536               & --    & --    & --    & --    & 6,144 \\
activation\_7          & Activation         & (None, 24, 24, 1536)  & 1536               & --    & --    & --    & --    & 0 \\
conv2d\_8              & Conv2D             & (None, 24, 24, 1536)  & 1536 filters       & 5×5   & 1×1   & same  & 2×2   & 58,982,400 \\
batch\_normalisation\_8& BatchNormalization & (None, 24, 24, 1536)  & 1536               & --    & --    & --    & --    & 6,144 \\
activation\_8          & Activation         & (None, 24, 24, 1536)  & 1536               & --    & --    & --    & --    & 0 \\
max\_pooling2d\_2      & MaxPooling2D       & (None, 12, 12, 1536)  & 1536               & 2×2   & 2×2   & valid & --    & 0 \\
flatten                & Flatten            & (None, 221184)        & 221184 features    & --    & --    & --    & --    & 0 \\
dense                  & Dense              & (None, 256)           & 256 units          & --    & --    & --    & --    & 56,623,360 \\
activation\_9          & Activation         & (None, 256)           & 256                & --    & --    & --    & --    & 0 \\
dropout                & Dropout            & (None, 256)           & 256                & --    & --    & --    & --    & 0 \\
dense\_1               & Dense              & (None, 256)           & 256 units          & --    & --    & --    & --    & 65,792 \\
activation\_10         & Activation         & (None, 256)           & 256                & --    & --    & --    & --    & 0 \\
dropout\_1             & Dropout            & (None, 256)           & 256                & --    & --    & --    & --    & 0 \\
dense\_2               & Dense              & (None, 1)             & 1 unit             & --    & --    & --    & --    & 257 \\
\hline
\label{tab:cnn_architecture}
\end{tabular}
\end{table*}

\bsp	
\label{lastpage}
\end{document}